\documentclass{aa}

\usepackage{graphicx}
\usepackage{txfonts}
\usepackage{lipsum}
\usepackage{subcaption}         % necessary for continued figures, example in section 3
\usepackage{lscape}             % to rotate a single page table, example in appendix.
\usepackage{placeins}           % useful with \FloatBarrier, to keep 
\usepackage{xcolor}
\usepackage{dblfloatfix}
\usepackage{hyperref}
\begin{document}

%%%%%%%%%%%%%%%%%%%%%%%%%%%%%%%%%%%%%%%%
% if you use custom commands in your title,
% ensure to check your title when submitting!
%%%%%%%%%%%%%%%%%%%%%%%%%%%%%%%%%%%%%%%%

%%%%%%%%%%%%%%%%%%%%%%%%%%%%%%%%%%%%%%%%
% Please separate each author with the \and command
%
% Use the \corrauth to provide the corresponding
% author address. It will be automatically inserted as 
% footnote in the PDF output.
%
% Please DO NOT include ORCIDs next to author names.
% Instead, please provide an active address for each coauthor:
% it will be automatically extracted by EDPS editorial system, 
% and co-authors will be be able to authenticate their ORCID.
%
% Only authenticated ORCIDs will be taken into account.
% ORCIDs included here will be removed.
%%%%%%%%%%%%%%%%%%%%%%%%%%%%%%%%%%%%%%%%

\title{The ALMaQUEST Survey} 
\subtitle{XVI: The Balmer decrement as a probe of molecular
gas in nearby kiloparsec-resolved galaxies}

\titlerunning{The ALMaQUEST Survey XVI: The Balmer decrement as a molecular gas probe}

\author{
Alice Concas\inst{1,2,3}\corrauth{alice.concas@sns.it}
\and
Sara L. Ellison \inst{4}
\and
Lihwai Lin\inst{5}
\and
Mallory D. Thorp\inst{6}
\and
Hsi-An Pan\inst{7}
\and
Simone Bianchi\inst{2}
\and
\\
Edvige Corbelli\inst{2}
\and
Leslie Hunt\inst{2}
}

\institute{
Scuola Normale Superiore, Piazza dei Cavalieri 7, 50126 Pisa, Italy
\and
INAF -- Osservatorio Astrofisico di Arcetri, Largo E. Fermi 5,
50125 Firenze, Italy
\and
Dipartimento di Fisica, Universit\`a di Cagliari, Monserrato University Campus, 09042 Monserrato (CA), Italy
\and
Department of Physics and Astronomy, University of Victoria, Finnerty Road, Victoria, British Columbia, V8P 1A1, Canada
\and
Institute of Astronomy and Astrophysics, Academia Sinica, Taipei 10617, Taiwan
\and
Argelander-Institut f\"ur Astronomie, Universit\"at Bonn, Auf dem H\"ugel 71, D-53121 Bonn, Germany
\and
Department of Physics, Tamkang University, No.151, Yingzhuan Road, Tamsui District, New Taipei City 251301, Taiwan
}

\date{Received August 30, 20XX}
%SF sample:      12173 Spaxels
%AGN sample:     222 Spaxels
%K01_SF sample:  2858 Spaxels
\abstract
{}
{We investigate the relation between molecular gas and dust extinction on
kiloparsec scales.}
% Methods
{We analysed 15,253 spaxels across 51 nearby galaxies with CO(1--0)
measurements and optical spectroscopy from the ALMA-MaNGA QUEnching and
STar formation (ALMaQUEST) survey. Dust extinction was traced by the Balmer
decrement (H$\alpha$/H$\beta$), while molecular gas was traced by the CO(1--0)
line intensity ($I_{\rm CO}$).}
% Results
{Focusing on the 12,173 spaxels classified as star-forming, we found a significant and robust
correlation between H$\alpha$/H$\beta$ and $I_{\rm CO}$
(Pearson $r = 0.61$, Spearman $\rho = 0.59$).
This correlation becomes even stronger when considering deprojected quantities
( $r = 0.65$,  $\rho = 0.64$),
revealing a close connection between the effective V-band optical depth ($\tau_V$) inferred from
the Balmer decrement and the molecular gas surface density
($\Sigma_{\rm mol}$), derived assuming a constant CO-to-H$_2$ conversion factor.
The observed $\Sigma_{\rm mol}$--$\tau_V$ relation is sub-linear, deviating
from the expectation for a simple foreground-screen geometry and suggesting
a more complex distribution of dust, molecular gas, and emitting regions,
and/or variations in the CO-to-H$_2$ conversion factor. Existing literature
prescriptions fail to reproduce the observed distribution over the full
extinction range. We parametrized this relation and derived a new empirical
calibration linking $\Sigma_{\rm mol}$ and $\tau_V$.
The relation is largely independent of galaxy stellar mass,
star formation rate, gas-phase metallicity, morphology, and specific star
formation rate, but it shows a secondary dependence primarily on inclination,
highlighting the role of geometry. The relation becomes less tight in both composite and active galactic nucleus (AGN)-dominated regions, which exhibit a substantially larger scatter than star-forming regions. Using the independent EDGE--CALIFA dataset, we show
that the ALMaQUEST calibration predicts $\Sigma_{\rm mol}$ with a scatter
of $\sim 0.3$ dex and no significant systematic offset ($-0.01$ dex),
demonstrating its applicability to independent kiloparsec-scale datasets.}  
% Conclusions
{Our calibration thus provides a practical empirical method
for estimating molecular gas surface density from optical spectroscopy alone,
without requiring direct CO observations.}


\maketitle
\nolinenumbers

%%%%%%%%%%%%%%%%%%%%%%%%%%%%%%%%%%%%%%%%%%%%%%%%%%%%%%%%%%%%%%
\section{Introduction}\label{intro}
Molecular gas constitutes the primary reservoir for star formation in
galaxies, as stars form through the collapse of cold, dense molecular
clouds. 
Characterising the molecular gas content of galaxies is therefore essential for understanding the regulation of star formation and the evolution of the interstellar medium (ISM; see recent reviews by \citealt{Tacconi2020, SaintongeCatinella2022}).

Direct measurements of molecular gas, however, remain observationally challenging. Molecular hydrogen (H$_2$), which dominates the molecular phase, lacks a permanent dipole moment and requires relatively high excitation temperatures, making it effectively invisible in the cold ISM. Its abundance must instead be
inferred through indirect tracers such as CO rotational transitions,
[CII] emission, or other molecular and atomic lines
\citep[e.g.][]{Bolatto2013}. Such observations, while feasible for individual galaxies with modern facilities such as the Atacama Large Millimeter/submillimeter Array (ALMA), are not yet available for large, statistically representative samples of order $10^{4\text{--}5}$ galaxies. As a result, spatially resolved measurements of $\Sigma_{\rm mol}$ on kiloparsec scales remain limited to relatively small samples of fewer than $\sim10^3$ nearby galaxies, even in recent surveys such as the ALMA Large Program KILOGAS\footnote{\url{https://kilogas.space/} (Kiloparsec Investigations of Local Objects' Gas and Star Formation; 2023.1.00224.L)}.

An attractive alternative is to use dust as a proxy for the gas content
\citep[e.g.][]{Issa1990,Draine2007,Magdis2011,Scoville2016}. Since dust
is well mixed with the ISM and traces both atomic and molecular gas, the
total gas surface density can be approximated through the dust-to-gas
ratio (DGR) as

\begin{equation}
\Sigma_{\rm gas} = \Sigma_{\rm HI} + \Sigma_{\rm H_2} =
\frac{\Sigma_{\rm dust}}{{\rm DGR}}.
\end{equation}
Because the dust surface density is related to the V-band optical depth ($\tau_V$) through
$\Sigma_{\rm dust} = \tau_V / \kappa_V$, where $\kappa_V$ is the dust mass absorption coefficient in the V band (namely, the opacity per unit dust mass; 
see e.g. \citealt{Draine2003,Draine2007}), this naturally implies a connection 
between gas surface density and optical depth, $\Sigma_{\rm gas} \propto \tau_V$, under the assumption of a uniform DGR. The optical depth $\tau_V$ therefore provides a physically motivated tracer 
of the dust column density, and hence of the total gas content (e.g. 
\citealt{CharlotFall2000,Brinchmann2013}). In practice, however, $\tau_V$ is not directly observable and must be inferred 
from indirect tracers, such as spectral energy distribution fitting, 
infrared-to-ultraviolet luminosity ratios, or emission-line diagnostics. In 
optical spectroscopic studies, it is most commonly derived from the Balmer 
decrement ($\mathrm{H}\alpha/\mathrm{H}\beta$), i.e. the ratio of the fluxes 
of hydrogen recombination lines.
Expressing the relation in terms of $\tau_V$ allows for a more direct 
physical interpretation and facilitates comparison with theoretical 
models and previous studies.

In the Milky Way, the relation between gas column density and dust extinction is supported by the classical measurements of \citet{Bohlin1978}, who found $\frac{N_{\rm H}}{E(B-V)}
\equiv \frac{N({\rm H\,I}) + 2N({\rm H}_2)}{E(B-V)}
= 5.8 \times 10^{21}\ {\rm cm}^{-2}\,{\rm mag}^{-1}$, where $N{\rm _H}$ accounts for both atomic and molecular hydrogen but does not include helium. Adopting $R_V = A_V/E(B-V) = 3.1$, this relation becomes $N_{\rm H}/A_V \simeq 1.87 \times 10^{21}\ {\rm cm}^{-2} \;{\rm mag}^{-1}$. Converting the hydrogen column density into a total gas surface density and applying a factor of 1.36 to account for helium then yields $\Sigma_{\rm gas} \simeq 20.3 \;A_V\ {\rm M_\odot \;pc}^{-2}$. A comparable calibration was obtained by \citet{Guver2009} using X-ray absorption measurements, who found $N_{\rm H}/A_V = (2.21 \pm 0.09) \times 10^{21}\ {\rm cm}^{-2}\;{\rm mag}^{-1}$. These results support an approximately linear
relation between gas column density and extinction in the local ISM,
where the foreground-screen approximation is often assumed to provide a
reasonable first-order description. Whether such a relation can be straightforwardly extended to external
galaxies is, however, unclear. On galactic and sub-galactic scales, the
spatial distribution of stars, gas, and dust is considerably more
complex than in the idealised foreground-screen picture, and radiative
transfer effects may significantly modify the observed extinction.

In external galaxies, \citet{Brinchmann2013} proposed a semi-theoretical
framework based on optical emission lines and photoionisation models to
infer the total gas column density. This approach has recently been
extended by \citet{ScholteSaintonge2023}, who derived a scale-dependent
relation between gas surface density and optical depth from optical
spectroscopy. However, both methods rely on model-dependent assumptions
and complex calibrations, making the inferred gas properties sensitive
to the adopted ISM conditions and photoionisation models.

Empirical calibrations have also been explored. Using integrated
CO(1--0) measurements from xCOLD GASS \citep{Saintonge2017} and optical
spectroscopy from Sloan Digital Sky Survey (SDSS) \citep{York2000}, \citet{ConcasPopesso2019} found
that the Balmer decrement correlates strongly with molecular gas mass in
local star-forming galaxies. Building on this result,
\citet{PopessoConcas2020} used the observed correlation to statistically
estimate the global molecular gas content of large samples of SDSS
star-forming galaxies without direct CO measurements.

On resolved scales, however, the picture remains less clear.
\citet{BarreraBallesteros2021} reported that the scatter in the
gas--extinction relation increases significantly at smaller spatial
scales, raising the question of whether a meaningful relation persists
at $\sim$1 kpc resolution. At the same time, several studies have suggested
that gas, dust, and star-forming regions remain locally coupled, albeit
in a geometry more complex than a simple foreground screen. For example,
using a sample of four nearby galaxies, \citet{Boquien2013} showed that
the far-ultraviolet-derived optical depth correlates with the total gas surface
density, but that the observed relation is highly sensitive to the
relative spatial distribution of dust, gas, and ionising sources,
implying that extinction cannot be interpreted within a simple
foreground-screen framework. Similarly, \citet{Kreckel2013} found a
correlation between Balmer-line extinction and dust mass surface
density, indicating that extinction-derived and emission-derived dust
tracers remain broadly consistent on kiloparsec scales, although the
relation departs from a simple linear scaling. Consistent with this picture, \citet{Hunt2023} found analogous connections between molecular gas and extinction in resolved dwarf galaxies, while \citet{Paspaliaris2025} reported  a similar behaviour in five nearby massive star-forming galaxies. In particular, the latter study found a strong correlation between $\Sigma_{\rm gas}$ and the extinction inferred from the Balmer decrement, with both $A_{V,\mathrm{BD}}$ and the extinction of young stars (derived from spectral energy distribution fitting; hereafter SED fitting) lying between the expectations for a foreground dust screen and a mixed dust--star geometry. Taken together, these results suggest that the existence, form, and
physical origin of a relation between molecular gas and dust extinction
on kiloparsec scales remain uncertain.

The ALMaQUEST survey (ALMA-MaNGA QUEnching and STar formation; e.g. \citealt{Lin2020, Ellison2024}) provides an ideal opportunity to investigate this question. It combines spatially resolved CO(1--0) observations from ALMA with integral field spectroscopy from the Mapping Nearby Galaxies at Apache Point Observatory (MaNGA; \citealt{Bundy2015}), enabling studies of the relation between molecular gas and optical dust extinction at a spatial resolution of approximately one kiloparsec in nearby galaxies. Compared to previous datasets such as EDGE--CALIFA, ALMaQUEST spans a wider range of galaxies, from starbursts to green-valley systems, enabling tests of the universality of the gas--dust extinction relation. 

In this work, we investigate whether a robust empirical relation exists
between molecular gas surface density, $\Sigma_{\rm mol}$, and optical
extinction traced by the Balmer decrement
($\mathrm{H}\alpha/\mathrm{H}\beta$) on kiloparsec scales, and evaluate
whether dust extinction can serve as a reliable predictor of molecular
gas content in star-forming regions. Such a calibration could substantially extend molecular gas studies to large spectroscopic samples for which direct CO observations are unavailable.

This paper is organised as follows. In Section~2 we describe the
ALMaQUEST survey, the data products, and the sample selection. In
Section~3 we present the observed extinction--molecular gas relation
and investigate its dependence on local and global galaxy properties and ionisation mechanisms. In
Section~4 we assess the predictive power of the derived calibration
using an independent dataset. In Section~5 we compare our results with
previous extragalactic prescriptions. In Section~6 we summarise our
conclusions and discuss the broader implications of this calibration for
future statistical studies of molecular gas in large optical
spectroscopic surveys.

Throughout this paper, we assume a lambda cold dark matter ($\Lambda$CDM) cosmology with
$H_{0}=70$ km s$^{-1}$ Mpc$^{-1}$, $\Omega_{M}=0.3$, and
$\Omega_{\Lambda}=0.7$, and adopt a \cite{Salpeter1955} initial mass
function (IMF). All logarithms are base ten and are denoted by $\log$.

%%%%%%%%%%%%%%%%%%%%%%%%%%%%%%%%%%%%%%%%%%%%%%%%%%%%%%%%%%%%%%
\section{ALMAQUEST survey and data products}\label{data}
The ALMA-MaNGA QUEnching and STar formation (ALMaQUEST; \citealt{Lin2019,Ellison2024}) survey consists of 66 galaxies selected from the MaNGA (MApping Nearby Galaxies at Apache Point Observatory, \citealt{Bundy2015}) survey followed up with ALMA $^{12}$CO($1-0$) observations through five programs: 2015.1.01225.S, 2017.1.01093.S, 2018.1.00558.S (PI: Lin), 2018.1.00541.S (PI: Ellison), and 2019.1.00260.S (PI: Pan). The sample combines targets selected to probe different star-formation regimes and galactic environments, including galaxies spanning the star-forming main sequence and the green valley, systems with central starbursts, and interacting galaxies with close companions and/or evidence of tidal features. We refer the reader to \cite{Ellison2024} for a detailed description of the sample selection. The main properties of the galaxies included in the final sample analysed in this work are listed in {Table~\ref{tab:sample} in Appendix~\ref{app_table}}. 

The ALMA and MaNGA observations have a matched spatial resolution (FWHM$\sim 2\farcs5$ corresponding to $\sim 1.5$ kpc at a median redshift of 0.03) and combined into a regular $0\farcs5$ ($\sim 0.3$ kpc) common grid. 
Detailed information about the ALMA observations, data reduction, and molecular gas maps
%, which usually extend up to 1-2 $R$/$R_e$, 
are reported by \cite{Lin2020}.
Briefly, the CO(1–0) integrated intensity maps (I$_{\rm CO}$, in K km s$^{-1}$) are converted into molecular gas surface densities ($\Sigma_{\rm mol}$) using a constant conversion factor of $\alpha_{\rm CO} = 4.3\ M_\odot\ (\mathrm{K\ km\ s^{-1}\ pc^2})^{-1}$,
including the contribution from helium \citep{Bolatto2013}. Although $\alpha_{\rm CO}$ is expected to vary with metallicity and local ISM conditions \citep[e.g.][]{Bolatto2013,Sandstrom2013,ChiangSandstrom2023}, we adopt a constant Milky Way value as a fiducial choice, consistent with previous ALMaQUEST studies. This choice provides a simple and uniform mapping between the observed CO intensity, $I_{\rm CO}$, and $\Sigma_{\rm mol}$, without introducing additional assumptions about the spatial dependence of the conversion factor. Importantly, because this mapping is linear, our calibration can be equivalently expressed in terms of the directly observed $I_{\rm CO}$. Users can therefore recover the corresponding CO intensity from the extinction-based calibration and subsequently apply their preferred $\alpha_{\rm CO}$ prescription to infer $\Sigma_{\rm mol}$. As discussed in Section \ref{fit_results}, variations in $\alpha_{\rm CO}$ may also be degenerate with uncertainties associated with the relative geometry of dust and emitting sources, making their specific impact difficult to isolate. We therefore leave the investigation of how spatially varying $\alpha_{\rm CO}$ prescriptions affect the resulting extinction--gas relation to future work. Throughout this paper, LOS surface densities refer to observed
(line-of-sight) quantities without inclination correction, while surface
densities indicate deprojected, face-on physical values.

Stellar masses ($M_{\star}$), star formation rates (SFRs), gas-phase metallicity at one effective radius (1 R$_e$),
and spatially resolved emission-line fluxes (corrected for Milky Way foreground extinction using the \citealt{Schlegel1998} dust maps and the \citealt{Cardelli1989} extinction law with $R_V=3.1$) are obtained from the public MaNGA data
processed with the PIPE3D pipeline \citep{Sanchez2016a,Sanchez2016b,Sanchez2022}.
Both the global and spatially resolved gas-phase
metallicities are expressed as $12 + \log(\mathrm{O/H})$ and are derived
using the O3N2 calibrator of \citet{Pettini2004}. To ensure a reliable analysis, we impose a signal-to-noise ratio (S/N)
cut of 5 on all optical emission lines (H$\beta$, [O,III]$\lambda5007$,
H$\alpha$, and [N,II]) and on the CO molecular line emission. Given the central role of the Balmer decrement ($\mathrm{H}\alpha/\mathrm{H}\beta$) in our analysis, we additionally require a S/N $>10$ on the Balmer decrement. Spaxels are classified according to their dominant ionisation mechanism
(star-forming, SF; active galactic nucleus, AGN; or composite) using the
Baldwin, Phillips, and Terlevich (BPT; \citealt{Baldwin1981})
diagnostic diagram
([\ion{O}{iii}]$\lambda5007$/H$\beta$ versus
[\ion{N}{ii}]$\lambda6584$/H$\alpha$) and the
criteria of \citet{Kauffmann2003} and \citet{Kewley2001}. We verified that additionally requiring SF spaxels to
be classified as star forming in the
[\ion{S}{ii}]$\lambda\lambda6717,6731$/H$\alpha$ versus
[\ion{O}{iii}]$\lambda5007$/H$\beta$ diagnostic diagram
\citep{Kewley2006} removes only $\sim0.7\%$ of the selected spaxels
and does not affect our results. As an additional check on the purity of our BPT-selected star-forming sample, we inspected the distribution of H$\alpha$ equivalent widths. Only 56 spaxels ($\sim0.5\%$ of the sample) have $\mathrm{EW}(\mathrm{H}\alpha) < -6\,\AA$, indicating that contamination from weak-line/retired regions is negligible \citep[e.g.][]{CidFernandes2011}. We therefore do not apply any additional EW(H$\alpha$) cut.
 
The Sérsic-fit axial ratio, $b/a$, from the NASA–Sloan Atlas (NSA) catalog\footnote{http://nsatlas.org/} is used as
an indicator of disc inclination. Inclination corrections are applied
assuming a thin-disc geometry, such that $\cos i = b/a$, following the methodology adopted in
previous ALMaQUEST studies (e.g. \citealt{Lin2020}). A fixed uncertainty of 0.05 is assumed for the observed $b/a$ values, consistent with typical uncertainties in Sérsic structural parameters derived from large optical surveys (e.g. \citealt{Lang2014}; \citealt{vanDerWel2014}). Finally, for each galaxy we use the morphological classification (Hubble T-type) from the MaNGA Visual Morphology Value-Added Catalogue for the full MaNGA DR7 \citet{VazquezMata2025}.

In total, 15,253 spaxels (12,173 SF, 222 AGN, and 2,858 composite)
across 51 galaxies satisfy all the selection criteria. The final galaxy
sample analysed in this work (magenta stars) is shown in the SFR--$M_{\star}$
plane (Fig.~1), overlaid on the full ALMaQUEST sample (66 galaxies; blue
circles indicate galaxies rejected based on the previous criteria) and the
MaNGA DR17 galaxy distribution (grey contours).
Using the final selected ALMaQUEST sample, we investigate the resolved relation between molecular gas surface density,
$\Sigma_{\rm mol}$, traced by CO emission assuming a constant
$\alpha_{\mathrm{CO}}$ conversion factor, and dust extinction, quantified
through the optical depth $\tau_V$ derived from the Balmer decrement, at
kiloparsec-scale resolution in nearby massive ($\log (M_{\star}/M_{\odot}) > 10.0$) galaxies spanning a redshift range of $z =  0.018$--$ 0.097$.

 %______________________________________________
   \begin{figure}%[!t]   ;Mstar_SFR_plane_Fig1.py 
   \centering
   \includegraphics[angle=0,width=\hsize]{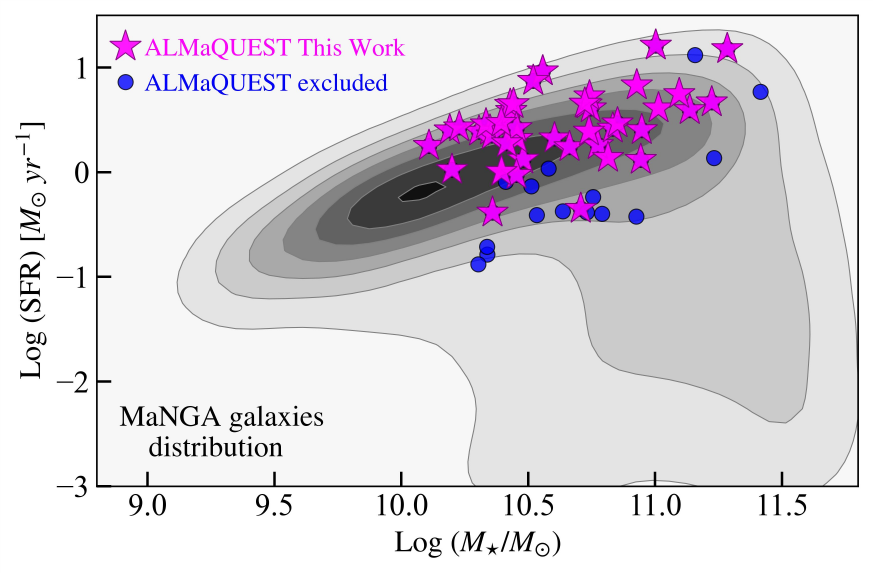}
   \caption[caption.]
  {Distribution of the ALMAQUEST sample in the global SFR--$M_{\star}$ plane. Grey contours trace the distribution of MaNGA DR17 galaxies. The 51 galaxies analysed in this work are shown as magenta stars, while galaxies excluded due to an insufficient number of star-forming spaxels are indicated by blue circles.
}
              \label{SFR_Mstar}%
   \end{figure}
%______________________________________________ 

 %______________________________________________
   \begin{figure}%[!t]   ;logSigmaH2_logTauVcosi.py superFinalFIT_totALMAQUEST_NEW.py
   \centering
   \includegraphics[angle=0,width=\hsize]%{logIco_BDEC_ALMAQUEST_fit.pdf}
   {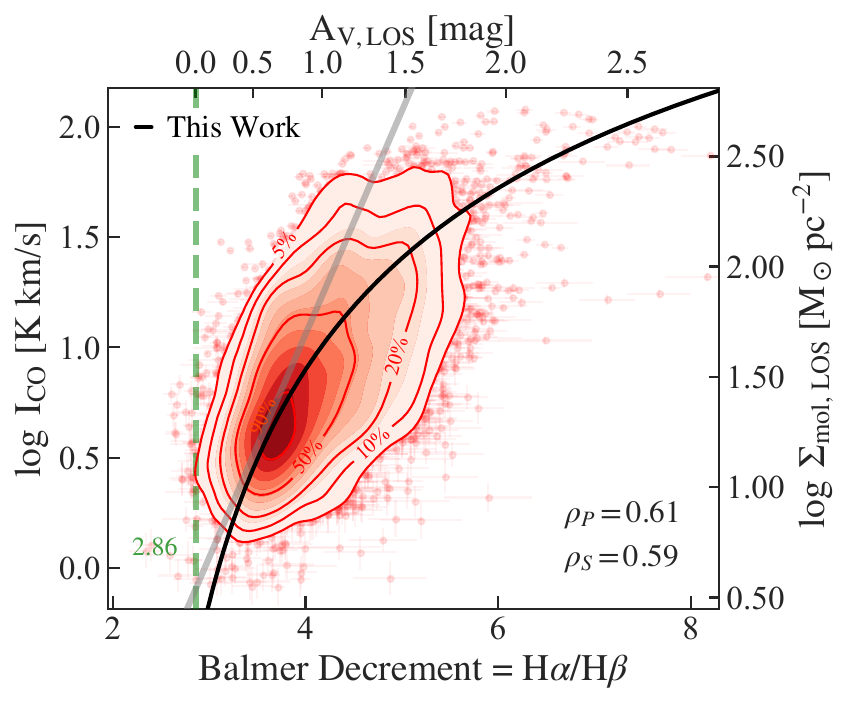}
   \caption[caption.]
  {Spatially resolved correlation between the observed CO(1--0) integrated intensity, $I_{\rm CO}$, and the Balmer decrement ($\mathrm{H}\alpha/\mathrm{H}\beta$) at 1~kpc scale for star-forming spaxels in the ALMaQUEST sample. Red points show individual spatial elements, while contours trace the density distribution at the 5, 10, 20, 50, and 90 percent levels. The solid black curve shows the best-fitting relation obtained in this work (Eq.\ref{fit} and \ref{eq_Sigma_BD}), assuming a representative axis ratio $(b/a)_{\rm ref}=0.65$ (the mean value of the sample; see Section~\ref{results}). {{The grey line shows the linear trend of the data and is included as a visual reference to highlight departures from linearity.}} The vertical green dashed line corresponds to the theoretical, unattenuated $\mathrm{H}\alpha/\mathrm{H}\beta$ flux ratio of 2.86. The upper x-axis shows the LOS V-band dust extinction, $A_V$, while the right y-axis shows the LOS molecular gas surface density, $\Sigma_{\rm mol}$ (assuming a constant $\alpha_{\mathrm{CO}}$ conversion factor). The strength of the correlation is quantified by the Pearson and Spearman coefficients.}
              \label{Fig2}%
   \end{figure}
%______________________________________________ 

\section{Results}

In this section, we present the main results of this work. We first examine 
the spatially resolved relation between the observed quantities, namely the 
CO integrated intensity ($I_{\rm CO}$) and the Balmer decrement 
($\mathrm{H}\alpha/\mathrm{H}\beta$), in star-forming spaxels. We then 
examine the corresponding physical relation between molecular gas surface 
density and optical depth ($\Sigma_{\rm mol}$--$\tau_V$), where $\tau_V$ is 
inferred from the Balmer decrement and allows for a more direct physical 
interpretation of the dust--gas connection. We derive an empirical 
calibration and investigate galaxy-to-galaxy variations about this relation, 
as well as their dependence on global galaxy properties and resolved 
gas-phase metallicity. We further test whether the relation holds in AGN and composite spaxels and assess the predictive power of the ALMaQUEST empirical 
calibration using the independent EDGE--CALIFA sample.

\subsection{The observed CO Intensity - Balmer decrement relation}
\label{results}
 
Fig.~\ref{Fig2} shows the spatially resolved relation between the observed CO(1--0) line intensity ($I_{\rm CO}$) and the Balmer decrement (BD = H$\alpha$/H$\beta$) for star-forming spaxels in the ALMaQUEST galaxy sample.
The data exhibit a statistically significant and robust monotonic correlation as indicated by a Spearman rank and Pearson correlation coefficient of {$\rho_S = 0.59$ and $\rho_P = 0.61$}, respectively and  p-values $< 0.001$. Visually, the relation is approximately linear at low
$\mathrm{H}\alpha/\mathrm{H}\beta$. Towards {higher} Balmer decrement
values (above $\mathrm{H}\alpha/\mathrm{H}\beta {\sim} 4$), the
distribution progressively departs from {the linear trend (grey line in the figure), indicating
a mild bending of the relation}. In this regime, a broad range of
$I_{\rm CO}$ values is observed at fixed $\mathrm{H}\alpha/\mathrm{H}\beta$,
indicating an increasing dispersion.

In the same figure, we also express the relation in terms of physical
quantities by converting the Balmer decrement
(H$\alpha$/H$\beta$) into the the line-of-sight V-band dust effective extinction\footnote{Following the nomenclature of \citet[Appendix A]{Calzetti2001}, the extinction inferred from the Balmer decrement should more generally be regarded as an `effective extinction', since for complex distributions of dust and emitting regions the observed dimming is not directly related to the true dust optical depth. We return to this distinction and its implications for the $\Sigma_{\rm mol}$--$\tau_V$ relation in Appendix~\ref{app1}.}, $A_{\rm V,\; LOS}$, and the
CO line intensity into the line-of-sight molecular gas surface density,
$\Sigma_{\rm mol,\; LOS}$.

Specifically, we assumed Case~B recombination in \ion{H}{ii} regions, with an electron temperature of 10{,}000~K and an electron density of $10^{2}\,\mathrm{cm^{-3}}$, corresponding to a theoretical, unattenuated $\mathrm{H}\alpha/\mathrm{H}\beta$ flux ratio of 2.86 \citep{Osterbrock2006}. Spaxels with $\mathrm{H}\alpha/\mathrm{H}\beta < 2.86$ {(30 spaxels}, corresponding to only $\sim0.2\%$ of the star-forming sample), which would formally imply negative extinction, were retained for completeness and shown in the figures, but are excluded from the fitting procedure.These values are most likely driven by measurement uncertainties and do not reflect physical extinction. We verified that excluding these spaxels does not affect our results. The colour excess was then defined as:
\begin{equation}
    E(B-V) =  \frac{2.5}{k(H\beta)-k(H\alpha)} \log\frac{(F_{H\alpha}/F_{H\beta})}{2.86},
\end{equation} 
where F$_{H\alpha}$ and F$_{H\beta}$ are the measured H$\alpha$ and H$\beta$ fluxes and $k(H\alpha)$ and $k(H\beta)$ are the extinction coefficients for the \citet{Cardelli1989}  MW extinction curve, respectively 2.53 and 3.61. 
The line-of-sight V-band dust effective extinction was derived as follows:
\begin{equation}
    A_{V, \rm LOS} = R_V \; E(B-V),
\end{equation}
with R$_V=3.1$ assuming a typical Milky Way value (\citealt{Fitzpatrick1999}; also used by \citealt{Draine2003}; \citealt{Kreckel2013} for similar studies). {The adoption of alternative commonly used optical extinction curves is expected to have a negligible impact on our results, given their similar wavelength dependence around H$\alpha$ and H$\beta$. The adopted $R_V=3.1$ corresponds to the standard Milky Way value and primarily affects the normalisation of the inferred extinction.} Finally, we convert the observed $I_{\rm CO}$ into line-of-sight
molecular gas surface density, $\Sigma_{\rm mol}$, by assuming a Galactic
CO-to-H$_2$ conversion factor of
$\alpha_{\rm CO}=4.3\,M_\odot\,(\mathrm{K\,km\,s^{-1}\,pc^2})^{-1}$,
including the contribution from helium \citep{Bolatto2013}.
{The potential effects of a variable $\alpha_{\rm CO}$ are briefly discussed in Section~\ref{comparison}, while a detailed investigation is deferred to a forthcoming paper.}
As the transformation from observables to physical quantities involves only multiplicative constants, the correlation and statistical tests remain unchanged. {This implies} the existence of a clear correlation between the line-of-sight molecular gas surface density, $\Sigma_{\rm mol}$ and the observed dust extinction, $A_V$, on kiloparsec scales in local massive star-forming galaxies.

The best-fit relation shown in Fig.~\ref{Fig2} (black solid line) is not derived directly in the observable $I_{\rm CO}$–BD plane, but is obtained from the fit performed in the physical $\Sigma_{\rm mol}$–$\tau_V$ space (see Section~\ref{fit_results}), and subsequently mapped back into observable quantities (eq. \ref{eq_Sigma_BD}).
The relation is essentially unbiased, with a median residual of $-0.014$ dex, but shows a substantial intrinsic scatter. The robust scatter is $\sigma_{\rm rob}$\footnote{$\sigma_{\rm rob} = 1.4826 \times \mathrm{MAD}$, where $\mathrm{MAD}$ (Median Absolute Deviation) is defined as $\mathrm{median}(|\Delta - \tilde{\Delta}|)$, with $\Delta$ denoting the residuals and $\tilde{\Delta}$ their median.}=$0.29$ dex (RMS = 0.32 dex), corresponding to an uncertainty of roughly a factor of two in $I_{\rm CO}$ (or equivalently $\Sigma_{\rm mol}$) at fixed Balmer decrement. This implies that, while statistically robust, the relation has limited predictive power for individual spaxels and should instead be interpreted in a statistical sense over large samples {(see Section~\ref{power}).}

 %______________________________________________
   \begin{figure}%[!t]   ;logSigmaH2_logTauVcosi.py superFinalFIT_totALMAQUEST_NEW.py
   % and superFinalFIT_totALMAQUEST_NEW_Bootstrapping.py for uncertainties 
   \centering
   \includegraphics[angle=0,width=\hsize]
   {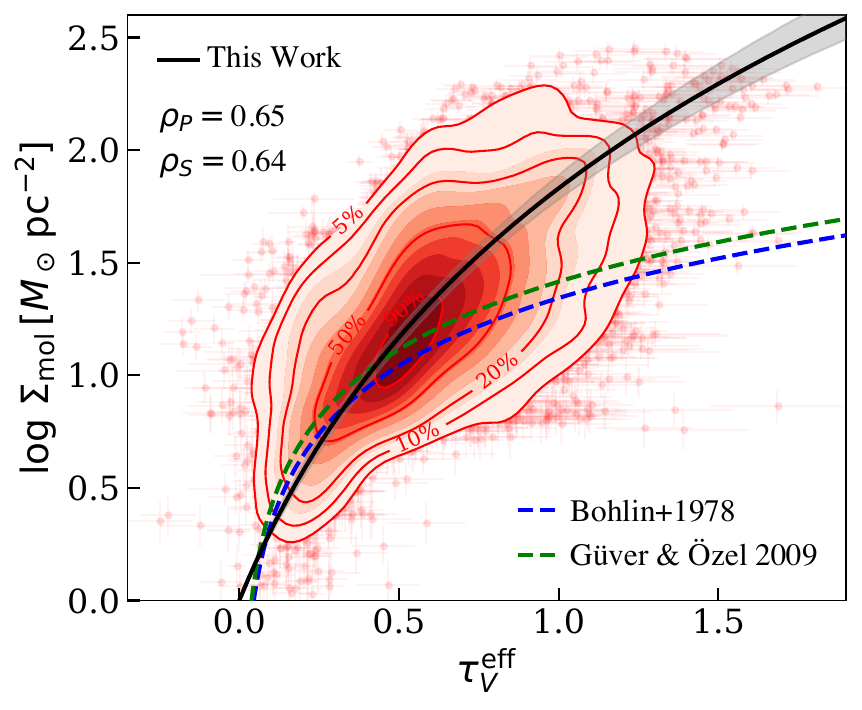}
   \caption[caption.]
  {Relation between face-on V-band optical depth, $\tau_{\rm V}^{\rm  eff}$, and molecular gas surface density, $\Sigma_{\rm mol}$, for star-forming spaxels in the ALMAQUEST sample. Red points show individual measurements, with contours enclosing 10, 20, 50, and 90 percent of the data density. The solid black line indicates the best-fitting relation (Eq.~\ref{fit}). The blue and green dashed lines correspond to the Milky Way simple foreground screen models from \citet{Bohlin1978} and \citet{Guver2009}, respectively. These models closely match the observed relation at low optical depths but begin to deviate at $\tau_{\rm V}^{\rm  eff}= 0.4-0.5$.}
              \label{Fig3}%
   \end{figure}
%______________________________________________ 

\subsection{The $\Sigma_{\rm mol}$--$\tau_V$ relation}\label{fit_results}

As discussed in the Introduction, gas and dust are tightly coupled. The total (molecular plus atomic) gas surface density, $\Sigma_{\rm gas}$, is related to the dust surface density, $\Sigma_{\rm dust}$, through the DGR as
\begin{equation}\label{sigmadustgas}
\Sigma_{\rm gas} =  \Sigma_{\rm mol} + \Sigma_{\rm atomic}= \frac{1}{{\rm DGR}} \times \Sigma_{\rm dust}.
\end{equation}
{In nearby massive spiral galaxies, $\Sigma_{\rm atomic}$ typically saturates at $\sim 10~M_\odot\,{\rm pc}^{-2}$, with the molecular component becoming progressively dominant at higher gas surface densities \citep{Bigiel2008,Leroy2008}. Since most of our CO-detected spaxels have $\Sigma_{\rm mol}\gtrsim10~M_\odot\,{\rm pc}^{-2}$, they predominantly probe this molecular-dominated regime. Therefore, for the bulk of our sample, we assume to first order that $\Sigma_{\rm gas} \approx \Sigma_{\rm mol}$. The atomic contribution may nevertheless become non-negligible towards the lowest $\Sigma_{\rm mol}$ values probed by our sample, and its impact will be investigated in a forthcoming paper.}

The dust surface density is related to the V-band optical depth as
\begin{equation}
\Sigma_{\rm dust} = \frac{\tau_V}{\kappa_V},
\end{equation}
where $\kappa_V$ is the V-band dust opacity (e.g.\ \citealt{Draine2003,Boquien2013,Galliano2018}). This leads to
\begin{equation}
\Sigma_{\rm mol} \approx \frac{\tau_V}{\kappa_V\,{\rm DGR}}.
\end{equation}
To estimate the molecular gas surface density in the plane of the galaxy and derive a face-on $\Sigma_{\rm mol}$, we deproject $\Sigma_{\rm mol,LOS}$ (Fig.~\ref{Fig2}) as
$\Sigma_{\rm mol}=\Sigma_{\rm mol,LOS} \times\cos i$, assuming $\cos i=b/a$.

In this work, we do not directly measure the true $\tau_V$ (which is proportional to the dust surface density). Instead, we infer the V-band extinction, $A_V$, from the Balmer decrement (Eqs.~2 and 3, where $A_{V}=A_{V, \rm  LOS}\times\cos i.$). The relation between these two quantities depends on the relative geometry of dust and emitting sources. For a uniform foreground screen,
\begin{equation}
A_V = 1.086\,\tau_V
\end{equation}
so that $A_V$ directly traces the true optical depth (therefore $\Sigma_{\rm mol} \propto \tau_V \propto A_V$.) For more complex and realistic configurations (where dust, gas, and emitters have a more complex relative geometry), this correspondence no longer holds. For example, for a uniform mixture of emitters and absorbers (e.g.\ \citealt{NattaPanagia1984,Disney1989,WittGordon1996,WittGordon2000}),
\begin{equation}
A_V = -2.5 \log\left(\frac{1 - e^{-\tau_V}}{\tau_V}\right),
\end{equation}
and the observed extinction (A$_V$) becomes progressively less sensitive to the true dust column at high optical depths. We explore the effect of different idealised dust--emitter geometries on the effective extinction inferred from the Balmer decrement in Appendix~\ref{app1}.  
Following the nomenclature of \citet[Appendix A]{Calzetti2001}, we defined the effective optical depth inferred from the Balmer decrement as
\begin{equation}
\tau_V^{\rm eff} \equiv \frac{A_{V}}{1.086}.
\end{equation}
This quantity equals the true optical depth, $\tau_V \propto \Sigma_{\rm dust}$, only for a foreground-screen geometry. The mapping between $\tau_V^{\rm eff}$ and $\tau_V$ for different dust--emitter geometries is explored in Appendix~\ref{app1}.

Figure~\ref{Fig3} shows the observed relation between $\Sigma_{\rm mol}$ and $\tau_V^{\rm eff}$ for star-forming spaxels in the ALMaQUEST sample. The blue and green dashed lines correspond to the Milky Way foreground-screen relations from \citet{Bohlin1978} and \citet{Guver2009}, respectively, which relate dust extinction to the total gas column density (atomic plus molecular; see also Section~\ref{comparison} for a comparison with the extragalactic literature). These relations closely match the observed ALMaQUEST trend at low optical depths, but begin to deviate at $\tau_V^{\rm eff} \sim 0.4-0.5$. At higher optical depths, the ALMaQUEST data show a systematic departure
from the MW relations, under the foreground-screen assumption, with $\Sigma_{\rm mol}$ increasing more rapidly
than predicted. The observed relation is
therefore non-linear in log–log space, showing a clear curvature towards higher optical depth. 

Several factors may contribute to the observed departure from the MW relations. First, the MW relations refer to the total gas surface density, including both atomic and molecular gas, whereas our measurements trace only the molecular component. This difference alone, however, is unlikely to explain the observed departure at high $\tau_V^{\rm eff}$ and high $\Sigma_{\rm mol}$, where the relative contribution of HI gas is expected to be small. Second, departures from the foreground-screen assumption may arise from a more complex relative geometry of dust, gas, and emitting sources. As discussed above and shown in Appendix~\ref{app1} and Figure~\ref{FigAPP}, such geometries are expected to produce deviations from the linear relation at high optical depths, qualitatively consistent with the regime in which the ALMaQUEST measurements depart from the MW relations. Finally, the assumption of a constant $\alpha_{\rm CO}$ may lead to an overestimate of $\Sigma_{\rm mol}$ at high $\Sigma_{\rm mol}$ and high $\tau_V^{\rm eff}$, where denser and more metal-rich environments may be preferentially sampled and a lower $\alpha_{\rm CO}$ may be expected. The impact of spatial variations in $\alpha_{\rm CO}$ on these results will be explored in detail in a forthcoming paper.

To account for the observed curvature, we adopted an empirical
parametrization to describe the relation. We fit the data using
orthogonal distance regression (ODR; implemented in \texttt{scipy}),
which accounts for uncertainties in both $\tau_V^{\rm eff}$ and
$\Sigma_{\rm mol}$, and assume a logarithmic functional form:

\begin{equation}\label{fit}
\log \Sigma_{\rm mol}
= a \, \log \!\left(1 + \frac{\tau_V^{\rm eff}}{\tau_0}\right).
\end{equation}
Here, $\tau_0$ defines the characteristic optical depth at which the
relation departs from the foreground-screen behaviour, while $a$ sets
the slope in logarithmic space. The two parameters are strongly
degenerate {when fitted simultaneously, likely because
the available molecular-gas data do not sufficiently sample the
low-surface-density regime required to independently constrain the
turnover. We therefore determine $\tau_0$ independently from the data,
identifying the optical depth at which the residuals relative to the
foreground-screen expectation begin to show a systematic departure.
This yields $\tau_0 = 0.45$ for the full sample (see
Fig.~\ref{Fig3}), which we adopt as the characteristic transition
scale and hold fixed when fitting $a$.}

{To estimate the uncertainties associated with this
procedure, we perform a galaxy-level bootstrap. In each realisation,
galaxies are resampled with replacement, and $\tau_0$ is redetermined
from the residuals relative to the foreground-screen relation using
the same criterion adopted for the full sample. We then fix $\tau_0$
to the transition scale recovered in that realisation and refit $a$
using ODR. The resulting bootstrap distributions therefore account
for the sample-to-sample variation in the empirically determined
transition scale and propagate this uncertainty into the fitted value
of $a$. From this procedure, we obtain
$\tau_0 = 0.45^{+0.10}_{-0.10}$ and
$a = 3.61^{+0.68}_{-0.49}$.}
The best-fitting relation has an RMS scatter of 0.31 dex and a robust
scatter $\sigma_{\rm rob}$ of 0.29 dex, and is shown as the black solid
line in Fig.~\ref{Fig3}.

Using the relation between $\tau_V^{\rm eff}$ and the Balmer decrement,
and considering our definition of $\Sigma_{\rm mol}$,
the empirical relation (Eq.~\ref{fit}) may be recast directly in terms of the observables
H$\alpha$/H$\beta$ and $I_{\rm CO}$ as:
\begin{equation}\label{eq_Sigma_BD}
\begin{aligned}
\log \Sigma_{\rm mol}
&= \log \left( I_{\rm CO}\,\alpha_{\rm CO}\,\cos i \right) \\
&= a\,\log\left[
1+\frac{6.61\,\cos i}{\tau_0}
\log\left(
\frac{F_{H\alpha}/F_{H\beta}}{2.86}
\right)
\right].
\end{aligned}
\end{equation}
{Equivalently, the relation can be written explicitly in terms of the observed CO intensity and Balmer decrement as}
\begin{equation}\label{eq_ICO_BD}
{
\log I_{\rm CO}
=
a\log\left[
1+\frac{6.61\cos i}{\tau_0}
\log\left(\frac{F_{\rm H\alpha}/F_{\rm H\beta}}{2.86}\right)
\right]
-\log(\alpha_{\rm CO}\cos i).
}
\end{equation}
Figure~\ref{Fig2} shows the empirical relation projected into observable space (black line) between $I_{\rm CO}$ and H$\alpha$/H$\beta$ for a representative axis ratio of $(b/a)_{\rm ref}=0.65$ (the mean value of the sample), closely matching the mean observed trend.

Although the calibration (Eq.~\ref{fit}) is derived assuming a constant $\alpha_{\rm CO}$, Eq.~\ref{eq_Sigma_BD} is expressed in terms of the directly observable CO intensity, $I_{\rm CO}$, and can therefore be rescaled for any alternative choice of $\alpha_{\rm CO}$, preserving the applicability of the empirical relation under different CO-to-H$_2$ conversion factors.

 %______________________________________________
   \begin{figure}%[!t]   ;residui_superNew_FINAL.py 
   \centering
   \includegraphics[angle=0,width=\hsize]
{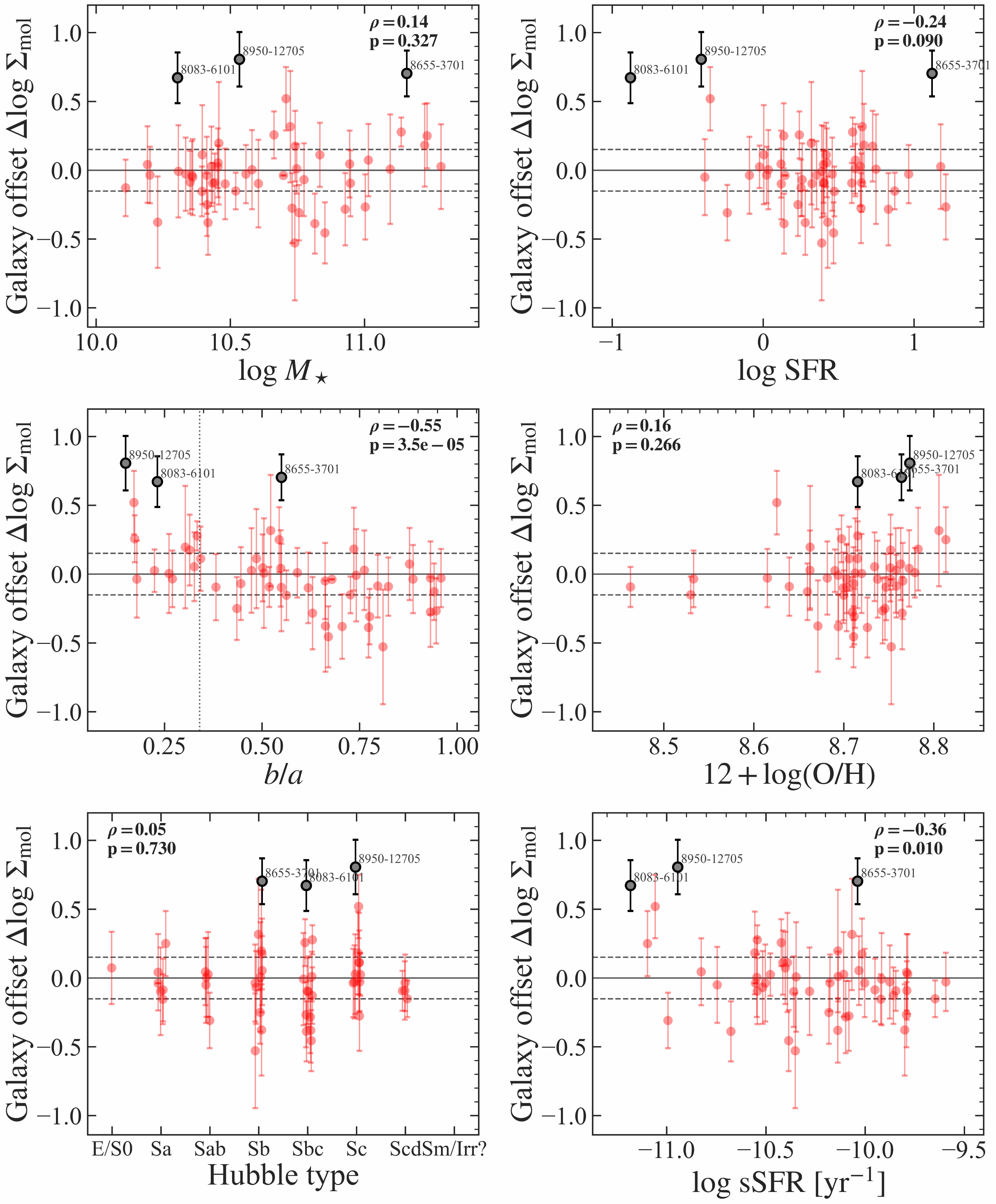}
\caption[caption.]
{Galaxy-by-galaxy offsets from the best-fitting $\tau_V^{\rm eff}$--$\Sigma_{\rm mol}$
relation as a function of stellar mass ($M_\star$), SFR, inclination
($b/a$), global metallicity ($12+\log(\mathrm{O/H})$), morphological type
(Hubble visual T-type), and sSFR. Vertical error bars
represent the robust scatter ($\sigma_{\rm rob}$) of the spaxel-by-spaxel
residual distribution within each galaxy. The solid horizontal line marks
zero offset, while the dashed lines indicate the $1\sigma$ robust scatter
of the galaxy residual distribution. Galaxies with the largest absolute
median residuals are highlighted with filled grey circles and labelled to
facilitate the identification of possible systematic trends with galaxy
properties. Pearson correlation coefficients and associated $p$-values are
reported in each panel. Among the galaxy properties considered, only inclination ($b/a$) exhibits
a statistically significant correlation with the residuals. This trend
becomes weaker after excluding highly inclined systems ($b/a < 0.34$){, dotted vertical line.}}
              \label{Fig4}%
   \end{figure}
%______________________________________________ 

\subsection{Residual trends with global galaxy properties}\label{res_galprop}

Having calibrated the empirical $\tau_{\rm V}^{\rm  eff}$–$\Sigma_{\rm mol}$ relation (for star-forming spaxels), we investigate whether the median galaxy-by-galaxy offset depends on global galaxy properties. Fig.~\ref{Fig4} shows the median residual for each galaxy as a function of $M_\star$, SFR, galaxy inclination (traced by the axis ratio $b/a$), global gas-phase metallicity ($12 + \log(\mathrm{O/H})$ from strong lines calibration), morphological classification (Hubble T-type\footnote{Corresponding to the numerical visual Hubble T-type from the MaNGA Visual Morphology Value-Added Catalogue (MVM-VAC), based on visual classifications of the full MaNGA DR17 sample (\citealt{VazquezMata2025}).)}, and specific SFR (sSFR=SFR/$M_\star$). The uncertainty is given by the robust standard deviation estimated $\sigma_{\rm rob}$. The Pearson correlation coefficient, {$\rho_{\rm P}$}, and corresponding p-value are reported in each panel.

No significant correlations are found between the galaxy
residuals and stellar mass, SFR, Hubble T-type, or global
metallicity. {A weak anti-correlation is found with sSFR
($\rho_{\rm P}=-0.36$), although it is statistically significant
according to the Pearson correlation test but not the Spearman test.}
By contrast, galaxy inclination, traced by the axis ratio $b/a$, shows
{the strongest correlation} with the residuals
($\rho_{\rm P}=-0.55$), with more inclined galaxies
(lower $b/a$) lying systematically above the mean
$\tau_V^{\rm eff}$--$\Sigma_{\rm mol}$ relation. To assess the robustness of this trend, we repeated the analysis after
excluding highly inclined systems ($b/a < 0.34$). {This
threshold approximately corresponds to $i>70^\circ$ under the thin-disc
approximation ($\cos i=b/a$), and was adopted to isolate the most highly
inclined systems, for which projection effects are expected to become
particularly important.} Following this cut, the
residual--inclination correlation becomes substantially weaker
{($\rho_{\rm P}=-0.31$, $p_{\rm P}=0.056$;
$\rho_{\rm S}=-0.32$, $p_{\rm S}=0.048$)}, while the weak sSFR trend
disappears, indicating that both trends are largely driven by the most
inclined galaxies.

The inclination dependence may reflect systematic effects
associated with projection, finite disc thickness, and increasingly
complex dust--emitter geometries in highly inclined systems, leading
to a behaviour that is not fully captured by the simple plane-parallel
deprojection adopted in Sect.~3.2. Similar inclination-dependent biases
have been reported in previous studies, showing that highly inclined
disc galaxies exhibit systematically higher extinction and biases in
derived photometric and structural properties due to projection and
radiative transfer effects (e.g. Driver et al. 2007; Grootes et al.
2013).

{This inclination dependence is also reflected in the most extreme deviations from the relation.} Of the three galaxies with the largest median residuals (MaNGA Plate-IFU 8950-12705, 8083-6101, and 8655-3701), highlighted in Fig.~4, two of these systems, 8950-12705 and 8083-6101, are among the most highly inclined galaxies in our sample ($b/a \lesssim 0.25$), {suggesting that their large offsets may represent extreme manifestations of the inclination-dependent effects discussed above.} In contrast, 8655-3701 has a substantially larger axis ratio
($b/a \sim 0.55$), indicating that inclination alone cannot account
for all the observed outliers. The three galaxies do not share similarly extreme values of the other global properties explored here,
suggesting that their large residuals cannot be straightforwardly
associated with stellar mass, SFR, metallicity, morphology, or
sSFR.

Overall, inclination is the only global galaxy property that shows a
robust correlation with the residuals. After excluding highly inclined
galaxies, no strong evidence for residual trends with the global galaxy
properties considered is found.

 %______________________________________________
\begin{figure*}
\centering % global_VS_single_galaxies_plot_BAorderNEW_linearTau_colorMet.py
\includegraphics[width=0.94\textwidth,height=\textheight,keepaspectratio]{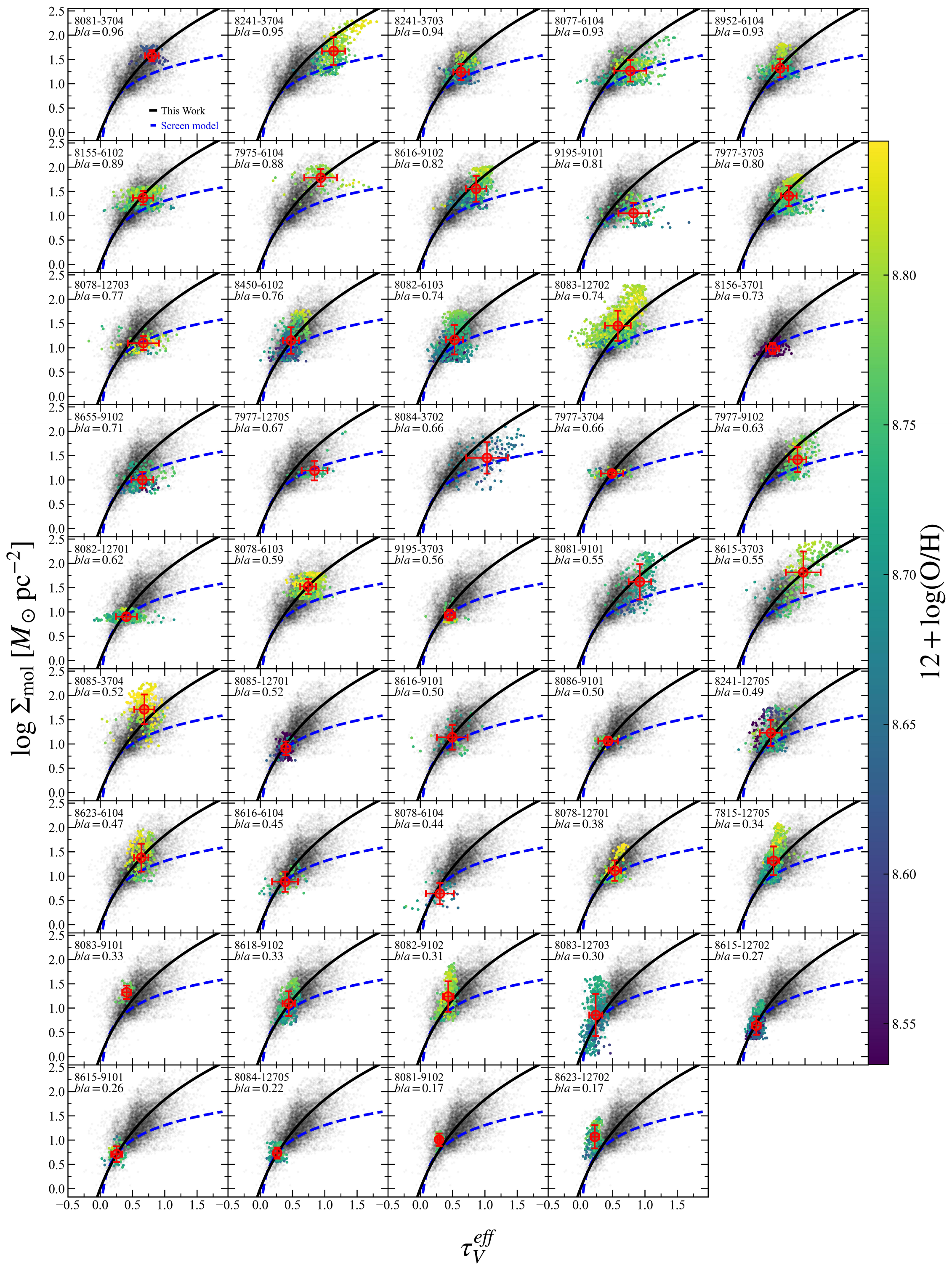}
\caption{Resolved $\tau_{\rm V}^{\rm eff}$--$\Sigma_{\rm mol}$ relation for individual ALMaQUEST galaxies. Grey points show all SF spaxels, while coloured points correspond to the galaxy identified in the upper-left corner of each panel (MaNGA plate--IFU), colour-coded by local gas-phase metallicity. Red symbols indicate the galaxy median values, with error bars showing the $1\sigma$ scatter of the spaxels. Panels are ordered by decreasing $b/a$ (from top to bottom). The solid black curve shows our best-fitting  relation (Eq.~\ref{fit}), while the dashed blue curve indicates \citet{Bohlin1978}. Although the resolved spaxels broadly follow the global relation, systematic galaxy-to-galaxy offsets are visible. Only galaxies with at least 25 star-forming spaxels (44 of the 51 galaxies in the sample) are shown for better visualisation.}
              \label{Fig5}%
   \end{figure*}
%______________________________________________ 

\subsection{The resolved $\tau_{\rm V}^{\rm  eff}$–$\Sigma_{\rm mol}$ relation: the role of metallicity}

To further investigate the origin of the galaxy-to-galaxy residuals,
Fig.~\ref{Fig5} shows the resolved $\tau_{\rm V}^{\rm  eff}$–$\Sigma_{\rm mol}$ relation for individual
galaxies. In each panel, the grey points represent the full sample of SF
spaxels used in this work, while the coloured points correspond to the spaxels belonging
to the galaxy identified in the panel. The spaxels are colour-coded according
to their local gas-phase metallicity. The solid black line indicates the
global best-fit $\tau_{\rm V}^{\rm  eff}$–$\Sigma_{\rm mol}$ relation (Eq.~\ref{fit}) derived in this work, while the dashed blue line shows the \cite{Bohlin1978} screen model.

In most galaxies, the spaxel distributions broadly follow the overall
shape of the global relation, indicating that the same underlying
$\tau_{\rm V}^{\rm eff}$--$\Sigma_{\rm mol}$ correlation is present on
resolved scales within individual systems. {Different
galaxies populate different regions of the
$\tau_{\rm V}^{\rm eff}$--$\Sigma_{\rm mol}$ plane, with their average
positions broadly following the global relation of Eq.~\ref{fit}. Indeed,
35 out of the 44 galaxies shown in Fig.~\ref{Fig5} ($\sim80\%$) have
their average position within the robust scatter of the global relation
($\sigma_{\rm rob}=0.30$ dex), with a median galaxy offset of only
$-0.03$ dex. Deviations from the global relation are nevertheless present,
particularly for the most highly inclined systems, consistent with the
galaxy-to-galaxy residual trends discussed in Sect.~3.3.}

{Interestingly, a few individual galaxies (e.g. 7977-12705,
8655-9102, 8084-3702, and partially 8077-6104) appear to remain
consistent with the \cite{Bohlin1978} foreground-screen line even at relatively high
$\tau_{\rm V}^{\rm eff}$, where the global relation departs from it.
This further illustrates the galaxy-to-galaxy diversity in the resolved
$\tau_{\rm V}^{\rm eff}$--$\Sigma_{\rm mol}$ relation.}

{Beyond these galaxy-to-galaxy variations, the metallicity
colour-coding reveals an additional trend among spaxels within individual
galaxies.}{At fixed $\tau_{\rm V}^{\rm eff}$, regions with higher
local metallicity tend to have higher $\Sigma_{\rm mol}$ than
lower-metallicity regions. Equivalently, local metallicity shows a
positive correlation with the residuals from the fiducial relation.
This trend is observed in the majority of the galaxies: 35/44
($\sim80\%$) show a positive residual--metallicity correlation, with a
median galaxy-by-galaxy Spearman coefficient of $\rho_{\rm S}=0.36$. The correlation is statistically significant
($p<0.05$) in 29/44 ($\sim66\%$) of the galaxies.} This indicates that
metallicity primarily affects the normalisation of the relation on
resolved scales, producing local vertical shifts in the
$\tau_{\rm V}^{\rm eff}$--$\Sigma_{\rm mol}$ plane.

To quantify this effect {over the full population of
spaxels}, we examined the dependence of the residuals of the fiducial
relation (Eq.~\ref{fit}) on local gas-phase metallicity. The residuals
show a weak but statistically significant positive correlation with
metallicity (Pearson $r=0.23$). A model including an additional
metallicity term removes this residual trend almost entirely, but reduces
the robust scatter by only $\sim0.01$ dex. Therefore, although local
metallicity contains some additional information beyond
$\tau_{\rm V}^{\rm eff}$, its contribution to the predictive power of the
relation is modest.

Overall, our results indicate that inclination and metallicity affect the
relation in different ways. {Inclination contributes to the
galaxy-to-galaxy variations, particularly for highly inclined systems,
most likely through projection effects and the increasingly complex
dust--emitter geometry. By contrast, local metallicity produces a
systematic but relatively weak secondary dependence within individual
galaxies.} Since accounting for metallicity reduces the robust scatter by
only $\sim0.01$ dex, we retain the single-parameter parametrization
presented in Eq.~\ref{fit}. A more detailed investigation of the role of
metallicity, including its impact on both the dust-to-gas ratio and the
CO-to-H$_2$ conversion factor, will be presented in future work.
 %______________________________________________
   \begin{figure*}%[!t]   ;plot_SF_AGN_composite_three_panel_with_residuals.py ;logSigmaH2_logTauVcosi_EDGECALIFA.py 
   \centering
   \includegraphics[angle=0,width=\hsize]{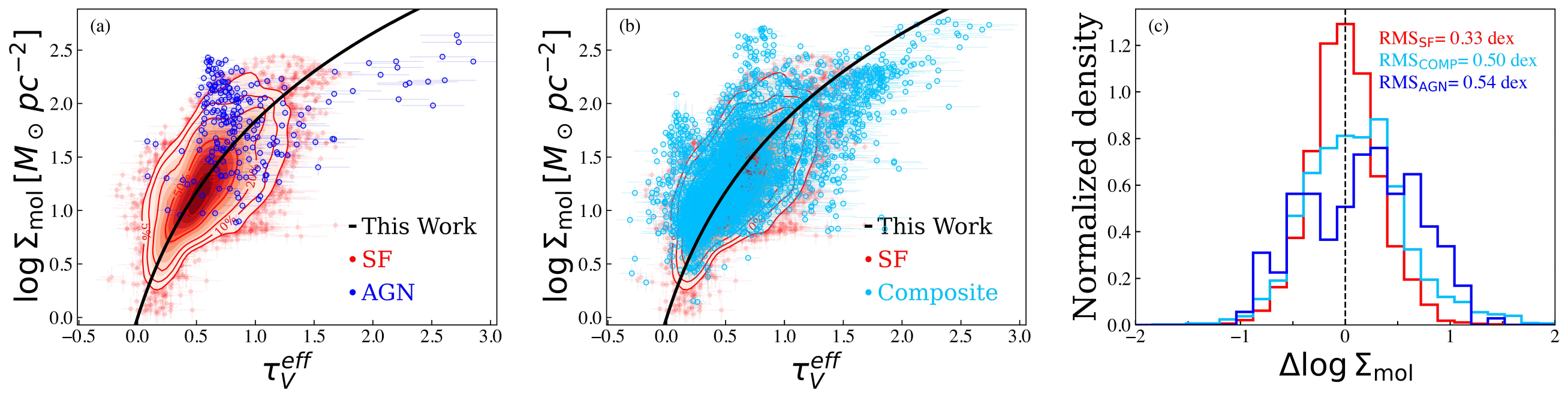}
   \caption{$\Sigma_{\rm mol}$--$\tau_V^{\rm eff}$ relation for SF, composite, and AGN spaxels. Panels (a) and (b) compare the SF relation (red density contours) with AGN (blue symbols) and composite (cyan symbols) spaxels, respectively. composite spaxels are defined as those lying between the Kauffmann et al.~(2003) and Kewley et al.~(2001) demarcation curves in the BPT diagnostic diagram. The black curve shows the best-fitting relation derived from the SF sample. Panel (c) presents the distributions of the residuals with respect to this relation. While composite spaxels broadly follow the SF relation, they exhibit a substantially larger residual scatter (${\rm RMS}=0.50$ dex compared to $0.33$ dex for SF spaxels). Pure AGN spaxels show the largest residual scatter (${\rm RMS}=0.54$ dex), indicating that both composite and AGN spaxels exhibit a substantially larger scatter about the SF relation.}
              \label{Fig6}%
   \end{figure*}
%______________________________________________ 

\subsection{AGN and composite spaxels in the $\tau_{\rm V}^{\rm  eff}$–$\Sigma_{\rm mol}$ relation}
We test whether the $\tau_{\rm V}^{\rm eff}$--$\Sigma_{\rm mol}$ relation
derived for star-forming (SF) spaxels in the previous subsections also
holds for AGN and composite spaxels. {AGN and composite
spaxels are classified using the
[\ion{O}{iii}]$\lambda5007$/H$\beta$ versus
[\ion{N}{ii}]$\lambda6584$/H$\alpha$ diagnostic diagram. AGN spaxels
are defined as those lying above the \cite{Kewley2001} demarcation line,
while composite spaxels are those located between the
\cite{Kauffmann2003} and \cite{Kewley2001} lines} (see
Section~\ref{data}). {As discussed in
Section~\ref{data}, additionally requiring SF spaxels to satisfy the
[\ion{S}{ii}]/H$\alpha$ diagnostic criterion removes only $\sim0.7\%$
of the SF sample.} As for the SF sample, we select only spaxels with S/N $>$ 5 in all the emission lines plus S/N $>$ 10 in the Balmer decrement.

Fig.~\ref{Fig6}(a,b) compares the distribution of AGN (blue symbols) and composite (cyan symbols) spaxels in the $\tau_{\rm V}^{\rm eff}$--$\Sigma_{\rm mol}$ plane with the SF spaxel distribution (red density contours) and the best-fitting relation (black curve) derived for the SF sample (Eq.~\ref{fit}). composite spaxels (panel b) broadly follow the same average trend defined by SF regions, although with a substantially larger scatter. In contrast, AGN spaxels (panel a) only partially overlap with the SF relation at low optical depths and exhibit the largest dispersion, spanning nearly one order of magnitude in molecular gas surface density at fixed $\tau_{\rm V}^{\rm eff}$. This behaviour is quantified in panel (c), which shows the residual distributions with respect to the SF best-fitting relation. The residual RMS increases from 0.33 dex for SF spaxels to 0.50 dex for composite spaxels and reaches 0.54 dex for AGN spaxels.

The progressive increase in the scatter from SF to composite and AGN spaxels is likely the result of several effects, including both observational uncertainties and intrinsic physical differences with respect to purely star-forming regions. composite spaxels occupy the transition region of the BPT diagram and therefore encompass a wider range of ionisation conditions than SF regions. In addition, the central regions of galaxies hosting composite and AGN spaxels often exhibit more complex gas, dust, and stellar distributions than purely star-forming regions. Consequently, the extinction inferred from the Balmer decrement and the molecular gas surface density may no longer trace the same physical conditions as in purely star-forming regions, while additional observational effects associated with the more complex structure of galaxy centres may also contribute to the observed scatter.

One possible contribution, particularly relevant for AGN spaxels, is related to the assumption of a fixed intrinsic Balmer decrement. Throughout this work we adopt an intrinsic H$\alpha$/H$\beta$ ratio of 2.86, appropriate for Case B recombination in star-forming regions. However, in AGN narrow-line regions the intrinsic Balmer decrement is expected to be higher (typically H$\alpha$/H$\beta \sim 3.1$) owing to the different physical conditions of the ionised gas, such as higher electron temperatures and densities \citep[see][]{Osterbrock2006}. Adopting a higher intrinsic H$\alpha$/H$\beta$ ratio would systematically reduce the inferred values of $\tau_V$, producing an approximately rigid horizontal shift in the $\tau_{\rm V}^{\rm eff}$--$\Sigma_{\rm mol}$ plane. However, such a shift alone cannot account for the substantially larger residual scatter observed for AGN spaxels.

A further contribution may arise from variations in the CO-to-H$_2$ conversion factor, $\alpha_{\rm CO}$. In AGN and galaxy centres, $\alpha_{\rm CO}$ is known to vary significantly owing to higher gas temperatures, velocity dispersions, and different gas physical conditions (e.g. \citealt{Downes1998, Leroy2011, Sandstrom2013, Bolatto2013}). Variations in $\alpha_{\rm CO}$ would introduce additional scatter in $\Sigma_{\rm mol}$ at fixed optical depth, further contributing to the observed dispersion.

Overall, these results indicate that the SF calibration provides a reasonable first-order description of composite spaxels, albeit with a residual RMS of 0.50 dex. In contrast, the much broader distribution of AGN spaxels suggests that the SF relation is a considerably poorer predictor of molecular gas surface density in AGN-dominated regions. If used, the inferred values should therefore be interpreted with an uncertainty of about 0.54 dex.

 %______________________________________________
   \begin{figure}%[!t]   ;logSigmaH2_logTauVcosi_EDGECALIFA.py 
   \centering
   \includegraphics[angle=0,width=\hsize]{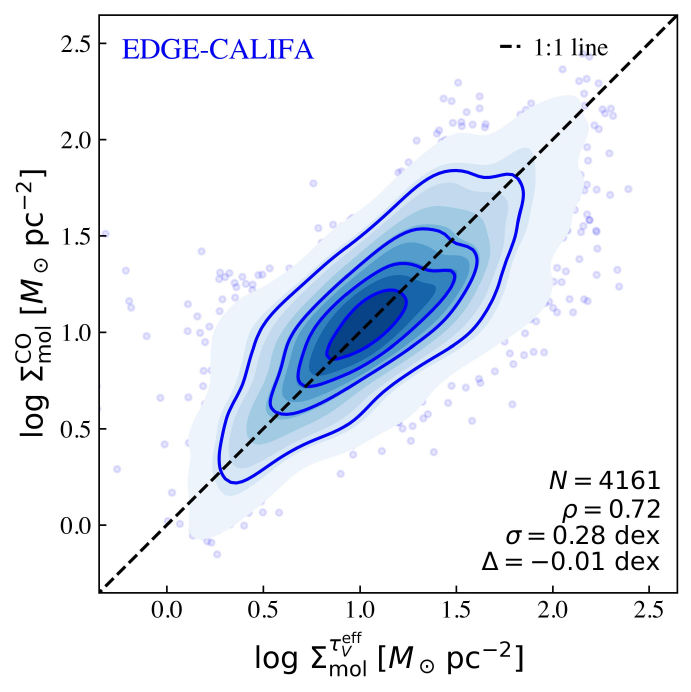}
   \caption[caption.]
 {Comparison between the molecular gas surface density {inferred from
$\tau_{\rm V}^{\rm eff}$ ($\Sigma_{\rm mol}^{\tau_{\rm V}^{\rm eff}}$)
using the empirical calibration derived in this work (Eq.~\ref{fit}),
and that measured from CO(1--0) observations (
$\Sigma_{\rm mol}^{\rm CO}$) in the independent EDGE--CALIFA survey.} The dashed line indicates the one-to-one
relation. Blue contours show the density distribution of the spaxels,
while light points represent individual measurements. The close
agreement with the one-to-one relation demonstrates the predictive
capability of the ALMaQUEST relation when
applied to an independent dataset, as quantified by the statistical
metrics (Pearson correlation, robust scatter, and median offset)
reported in the panel.}
              \label{Fig7}%
   \end{figure}
%______________________________________________ 

\section{Predictive power of the $\Sigma_{\rm mol}$--$\tau_{\rm V}^{\rm  eff}$ relation}\label{power}

In the previous sections, we established an empirical relation between
dust extinction, parametrized by the effective optical depth
$\tau_{\rm V}^{\rm  eff}$, and molecular gas surface density,
$\Sigma_{\rm mol}$, using the star-forming spaxels of ALMaQUEST. We
showed that the relation holds on resolved scales within individual
galaxies, with scatter driven primarily by inclination, while
metallicity introduces only a mild secondary variation in the normalisation. Here
we test whether $\tau_{\rm V}^{\rm  eff}$, or equivalently the Balmer
decrement, can be used as a practical tracer of $\Sigma_{\rm mol}$ in
resolved SF regions of nearby galaxies.

To assess the predictive power of the ALMaQUEST relation, we apply
Eq.~\ref{eq_Sigma_BD} to an independent sample from the EDGE--CALIFA
survey \citep{Bolatto2017}. EDGE--CALIFA combines CARMA CO(1--0)
observations with optical IFU spectroscopy from CALIFA, providing
resolved measurements of $I_{\rm CO}$ and Balmer-line emission at a
spatial resolution comparable to that of ALMaQUEST
(\citealt{Bolatto2017, Wong2024}). We use the squared-grid downsampled
product \texttt{edge\_carma.2dsmo7.hdf5} (Sect.~2.5 of
\citealt{Wong2024}), in which the Pipe3D optical maps are convolved to
a $7''$ Gaussian PSF to match the CARMA resolution and then
downsampled by retaining one pixel out of every three in both R.A. and
Dec.

We retaining only spaxels with $\mathrm{S/N}>3$ in all
emission lines and classified as star-forming according to the
\citet{Kauffmann2003} diagnostic diagram. This yields 4167 spaxels. For
each spaxel, we estimate the predicted molecular gas surface density,
$\Sigma_{\rm mol}^{\rm PRED}$, from the Balmer decrement using
Eq.~\ref{eq_Sigma_BD}, and compare it with the observed value derived
from the CO measurements,
$\Sigma_{\rm mol}^{\rm OBS}=I_{\rm CO}\alpha_{\rm CO}$, adopting
$\alpha_{\rm CO}=4.3\ M_\odot\ (\mathrm{K\ km\ s^{-1}\ pc^2})^{-1}$
\citep{Bolatto2013} as for the ALMaQUEST sample.

Fig.~\ref{Fig7} compares $\Sigma_{\rm mol}^{\rm PRED}$ and
$\Sigma_{\rm mol}^{\rm OBS}$. The two quantities are strongly
correlated, with a Pearson coefficient of $r=0.72$. The median offset
is small ($-0.01$ dex), indicating negligible bias, while the dispersion
around the one-to-one relation is $0.32$ dex, with a robust scatter of
$0.28$ dex estimated from the median absolute deviation.

This scatter is broadly comparable to, and potentially smaller than, that observed in previous empirical dust--gas and extinction--gas scaling relations in nearby galaxies (e.g. \citealt{Boquien2013, Sandstrom2013, Grootes2013, Kreckel2013, BarreraBallesteros2021, ScholteSaintonge2023, Paspaliaris2025}). 

Most spaxels lie close to the one-to-one relation, although moderate
dispersion remains. This likely reflects a combination of measurement
uncertainties and intrinsic variations in ISM conditions, including
differences in dust geometry (and so inclination), dust to gas ratio, and
the CO-to-H$_2$ conversion factor.

These results demonstrate that dust extinction traced by
$\tau_{\rm V}^{\rm  eff}$, or equivalently by the Balmer decrement, provides
a reliable predictor of molecular gas surface density on resolved
scales. The $\tau_{\rm V}^{\rm  eff}$--$\Sigma_{\rm mol}$ relation derived
from ALMaQUEST enables $\Sigma_{\rm mol}$ to be estimated directly from
optical spectroscopy with an accuracy of $\sim0.3$ dex, even in the
absence of direct CO observations.

\begin{figure}
\centering

\includegraphics[angle=0,width=\hsize]{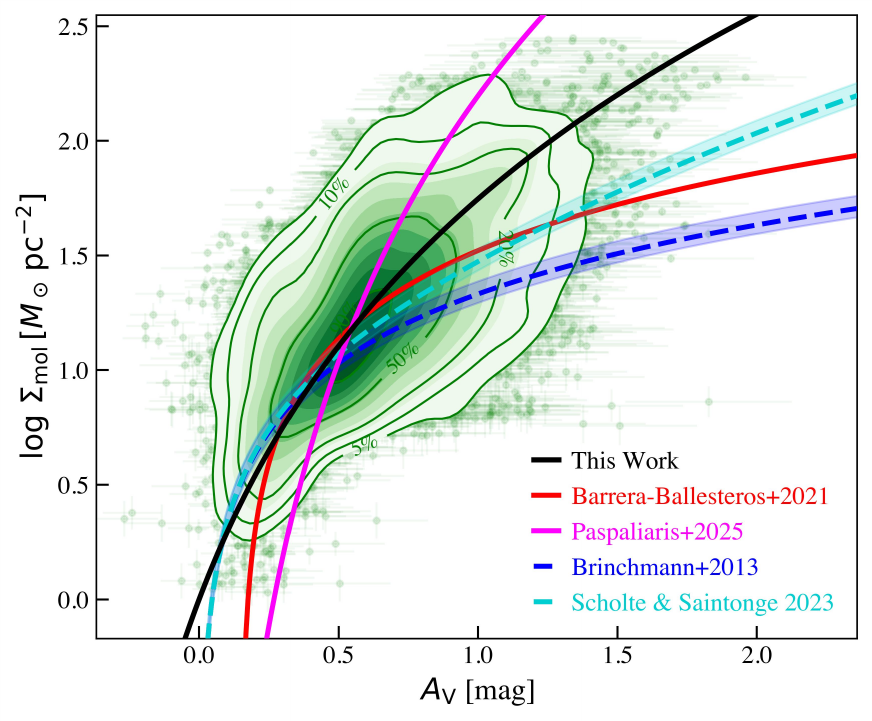}

\caption{ALMaQUEST $\Sigma_{\mathrm{mol}}$--$A_V$ spaxel
density distribution (green contours and individual points) compared with
previous extragalactic relations. The solid black line indicates the
best-fitting relation derived in this work. Literature relations include
\citet{Brinchmann2013} and \citet{ScholteSaintonge2023} (total gas,
$\Sigma_{\mathrm{gas}}=\Sigma_{\mathrm{mol}}+\Sigma_{\mathrm{HI}}$, dashed
lines), \citet{Paspaliaris2025}, and \citet{BarreraBallesteros2021} relations
(molecular gas only, solid lines). Shaded regions
around the relations from \citet{Brinchmann2013} and
\citet{ScholteSaintonge2023} indicate the variation expected from
metallicity-dependent changes in the DGR. None of the
literature relations reproduce the full ALMaQUEST
$\Sigma_{\mathrm{mol}}$--$A_V$ distribution. In particular, the relations
from \citet{Brinchmann2013}, \citet{ScholteSaintonge2023}, and
\citet{BarreraBallesteros2021} increasingly deviate from the ALMaQUEST
relation towards high $A_V$, while \citet{Paspaliaris2025} predicts a
substantially steeper dependence on $A_V$.}
\label{Fig8}%
\end{figure}

\section{Comparison with extragalactic relations}\label{comparison}

In this section, we compare the observed $\tau_{\rm V}^{\rm  eff}$--$\Sigma_{\rm mol}$
relation derived in Sect.~\ref{results} with previous extragalactic
prescriptions. For consistency with the literature, we express the
extinction in terms of the deprojected visual extinction,
$A_V = 1.086\,\tau_{\rm V}^{\rm  eff}$, and compare $A_V$ as a function of
$\Sigma_{\rm mol}$ (Fig.~\ref{Fig8}).

We first consider semi-empirical prescriptions. As discussed in
Sect.~\ref{intro}, \citet{Brinchmann2013} and
\citet{ScholteSaintonge2023} derived $A_V$--$\Sigma_{\rm gas}$ relations
based on photoionisation models coupled with metallicity-dependent
DGRs, where
$\Sigma_{\rm gas} = \Sigma_{\rm mol} + \Sigma_{\rm HI}$. To compare these
relations with our ALMaQUEST measurements, we estimate the DGR using the
gas-phase metallicities of the ALMaQUEST spaxels together with the
DGR--metallicity calibration of \citet{Casasola2022}. As in our fiducial
analysis, we assume a constant $\alpha_{\rm CO}$ and evaluate the
semi-empirical relations at the 16th, 50th, and 84th percentiles of the
ALMaQUEST metallicity distribution. For the
\citet{ScholteSaintonge2023} prescription, we adopt a physical scale of
1.5 kpc to match the average spatial resolution of the ALMaQUEST data.

As shown in Fig.~\ref{Fig8}, neither prescription (blue and cyan curves)
reproduces the ALMaQUEST spaxel distribution (green contours) or our
best-fitting relation (black curve). In particular, both relations fail
to match the locus of the data at high extinction
($A_V \gtrsim 0.5$ mag), underpredicting the normalisation and failing
to reproduce the observed curvature. The discrepancy therefore reflects
not only a normalisation offset, but also a mismatch in the functional
form of the relation, with both prescriptions predicting trends that are
too shallow to capture the steep rise of $\Sigma_{\rm mol}$ at high
extinction.

Several factors may contribute to these differences. First, the prescriptions
of \citet{Brinchmann2013} and \citet{ScholteSaintonge2023} relate dust
extinction to the total gas surface density,
($\Sigma_{\rm gas}=\Sigma_{\rm mol}+\Sigma_{\rm HI}$), whereas our measurements
trace only the molecular component. This difference is expected to be most
relevant at low extinction, where the HI contribution may represent
a larger fraction of the total cold gas, and is therefore unlikely to
explain the increasing discrepancy observed towards high $A_V$. Second, our
$\Sigma_{\rm mol}$ measurements rely on the conversion of the observed
CO(1--0) intensity using a constant $\alpha_{\rm CO}$, whereas
the semi-empirical prescriptions do not rely on a direct CO-based estimate of
the molecular gas content. Variations in $\alpha_{\rm CO}$ could therefore
alter the shape and normalisation of the observed ALMaQUEST relation,
potentially contributing to the discrepancy at high extinction; their impact
will be explored in future work. Finally, the increasing discrepancy at high extinction may also reflect differences in the underlying dust--gas geometry. As discussed in
Appendix~\ref{app1} and illustrated in Fig.~\ref{FigAPP}, the effects of a
complex spatial distribution of dust, gas, and emitting regions are expected
to become increasingly important at high optical depths, causing the
Balmer-decrement extinction to deviate from a foreground screen like trend.
This effect may therefore contribute to the growing
discrepancy between the ALMaQUEST relation and the semi-empirical
prescriptions towards high $A_V$.

We next consider observationally derived extragalactic relations.
\citet{Piotrowska2020} proposed a metallicity-dependent extension of the
foreground-screen model calibrated on Milky Way clouds. As discussed in
Sect.~\ref{fit_results}, however, foreground-screen models fail to
reproduce the ALMaQUEST behaviour at high extinction and are therefore
not shown in Fig.~\ref{Fig8}.

Using the EDGE--CALIFA sample,
\citet{BarreraBallesteros2021} derived a linear extinction--gas relation,
$\Sigma_{\rm gas} = 25\,A_V$ (their Sect.~4.3; cf.\ $26\,A_V$ quoted in
the abstract, consistent within the uncertainties), assuming a constant
atomic contribution of
$\Sigma_{\rm HI} = 6\ \mathrm{M_\odot\ pc^{-2}}$ per spaxel. They also
reported increasing scatter towards smaller spatial scales, including the
spatial scales probed in this work. In contrast, our measurements show a
tighter relation, as quantified by the Spearman and Pearson correlation
coefficients presented in Sect.~\ref{results}. In Fig.~\ref{Fig8}, we show
the molecular-only counterpart of their relation (solid red line), obtained
by subtracting the assumed atomic contribution,
$\Sigma_{\rm mol} = 25\,A_V - 6\ \mathrm{M_\odot\ pc^{-2}}$, to enable a
direct comparison with our measurements. The resulting relation increasingly
deviates from the ALMaQUEST distribution towards high $A_V$. This may appear
at odds with the result presented in Sect.~\ref{power}, where we showed that
our relation successfully recovers the trend observed in the EDGE--CALIFA
data.

A likely contributor to this apparent discrepancy is the
different geometrical treatment of the two quantities. In our analysis, we
correct $A_V$ for inclination to ensure consistency with the deprojected gas
surface densities. This is required for a physically consistent comparison,
as we effectively use $A_V$ (or $\tau_V$) as a proxy for dust surface density
and test its scaling with $\Sigma_{\rm mol}$ (see Eqs.~4 and 5). Both
quantities should therefore refer to the same geometry, either projected or
deprojected (e.g. \citealt{Brinchmann2013}). In contrast, \cite{BarreraBallesteros2021} deproject
$\Sigma_{\rm gas}$ while retaining $A_V$ as a line-of-sight quantity
(denoted as $A_{V,\mathrm{LOS}}$ in this work). This introduces a geometrical
mismatch that may affect both the normalisation and shape of the inferred
relation, since $\Sigma_{\rm gas}$ is reduced by a factor $\cos(i)$ while
$A_V$ remains unchanged. In addition, their analysis includes all
$\sim1\,{\rm arcsec}^2$ pixels from the maps, resulting in substantial
oversampling and correlated measurements (see \citealt{Wong2024}), which
may also affect the inferred scaling. Finally, the assumption of a constant
$\Sigma_{\rm HI}$ across all spaxels introduces an additional source of
uncertainty, as the atomic gas surface density is expected to vary both
within and among galaxies.

More recently, \citet{Paspaliaris2025} investigated the resolved relation
between molecular gas surface density and Balmer-decrement extinction in five
nearby spiral galaxies at a similar spatial resolution ($0.86$--$1.33$ kpc).
Consistent with our findings, they report a statistically significant
correlation between $\Sigma_{\rm mol}$ and $A_V$, with Pearson and Spearman
coefficients of $\rho_{\rm P}=0.62$ and $\rho_{\rm S}=0.78$ (their Fig.~5,
central panel). After correcting for differences in the adopted extinction
law (they use the \citealt{Kreckel2013} prescription, whereas we adopt the
\citealt{Cardelli1989} extinction curve), their relation (magenta curve in
the figure) exhibits a substantially steeper dependence of
$\Sigma_{\rm mol}$ on $A_V$ than found for ALMaQUEST. Although the two
relations overlap over a limited intermediate extinction range, they
diverge towards both lower and higher $A_V$. This may reflect differences in the
adopted fitting methodology and will be investigated further in future work.

Overall, these comparisons show that the currently available extragalactic
relations do not reproduce the full ALMaQUEST $\Sigma_{\rm mol}$--$A_V$
distribution, with the observed discrepancies likely reflecting different
physical and methodological effects for semi-empirical and observationally
calibrated relations. The impact of adopting a variable $\alpha_{\rm CO}$
on the ALMaQUEST relation will be explored in future work.

\section{Summary and conclusions}
Using 15,253  (SF, AGN, and composite) spaxels across 51 nearby galaxies from the
ALMaQUEST survey, we have investigated the relation between molecular
gas and dust extinction on kiloparsec scales by combining CO(1--0) observations with optical nebular extinction traced by the Balmer
decrement. Our main results are as follows:

\begin{enumerate}

\item We find a significant correlation between the Balmer decrement (H$\alpha$/H$\beta$) and the CO(1--0) intensity ($I_{\rm CO}$) ($\rho_S = 0.59$, $\rho_P = 0.61$, p-values $< 0.001$), which increases after correcting for disc inclination ($\rho_S = 0.64$, $\rho_P = 0.65$), indicating a robust connection between dust extinction and molecular gas surface density on resolved scales.

\item Under the assumption of a constant CO-to-H$_2$ conversion factor,
the observed $\tau_{\rm V}^{\rm  eff}$--$\Sigma_{\rm mol}$ relation is
sub-linear and departs significantly from the expectation for a simple
foreground-screen geometry. This discrepancy may reflect either a more complex relative geometry of dust, gas, and emitting sources, which can cause $\tau_V^{\rm eff}$ to underestimate the true dust optical depth (see Figure \ref{FigAPP}), or variations in $\alpha_{\rm CO}$, with a lower conversion factor in the dense, metal-rich regions preferentially sampled at high $\Sigma_{\rm mol}$ and $\tau_V^{\rm eff}$. The fact that the MW relations include both atomic and molecular gas, whereas our measurements trace only the molecular component, may also contribute, although this effect is expected to be less important in the high-surface-density regime where the largest deviations are observed.

\item We derive a new empirical calibration linking $\tau_{\rm V}^{\rm  eff}$ and $\Sigma_{\rm mol}$ (Eq. 10; Fig.~\ref{Fig3}), which accurately reproduces the observed ALMaQUEST distribution. The relation can be recast in terms of the observable quantities, namely the Balmer decrement and $I_{\rm CO}$ (Eq. 11; Fig.~\ref{Fig2}), and therefore does not require an explicit assumption on the CO-to-H$_2$ conversion factor $\alpha_{\rm CO}$.

\item The relation is largely independent of stellar mass, gas-phase
metallicity, morphology, SFR and sSFR. A significant correlation with the
residuals is found only for galaxy inclination, although this trend
becomes substantially weaker after excluding highly inclined systems,
suggesting that projection and geometrical effects may contribute to the
observed galaxy-to-galaxy scatter.

\item Local gas-phase metallicity introduces secondary
variations in the normalisation of the relation within individual
galaxies, but does not significantly modify its overall shape.

\item The relation derived for SF regions provides a reasonable first-order description of composite spaxels, although with an increased residual scatter of 0.50 dex. AGN spaxels show an even broader distribution around the SF relation, with a residual scatter of 0.54 dex, making the SF calibration a substantially less precise predictor of $\Sigma_{\rm mol}$ in AGN-dominated regions. This increased dispersion likely reflects a combination of more complex physical conditions and systematic effects.

\item Applying the calibration to the independent EDGE--CALIFA sample,
we recover molecular gas surface densities with a scatter of
$\sim0.3$ dex, demonstrating that optical extinction provides a
reliable predictor of $\Sigma_{\rm mol}$ on resolved scales even in the
absence of direct CO observations.

\item Compared to previous extragalactic prescriptions, our empirical
relation provides a significantly better description of the observed
extinction--molecular gas distribution over the full dynamic range
probed by ALMaQUEST.

\end{enumerate}

Overall, our results establish dust extinction traced by the Balmer
decrement as a practical and physically motivated proxy for molecular
gas surface density in SF regions of nearby galaxies. This
provides a simple empirical route to estimate resolved molecular gas
content from optical IFU spectroscopy alone, offering a valuable tool
for extending molecular gas studies to large spectroscopic samples
lacking direct CO observations. In particular, this calibration may
enable statistical estimates of molecular gas content for the
$\sim$10,000 spatially resolved galaxies observed by the SDSS-IV/MaNGA
survey (\citealt{Bundy2015}), {as well as
for other existing and forthcoming spatially resolved spectroscopic
datasets. These include spatially resolved observations with the
James Webb Space Telescope (JWST) and, in the future, the Extremely
Large Telescope (ELT), which will provide an opportunity to test and
potentially extend this approach to increasingly smaller physical scales
and to galaxies at cosmic noon and beyond.} Future work will investigate the role of variations in the CO-to-H$_2$ conversion factor and dust-to-gas ratio, as well as the effects of complex dust--gas--emitter geometries and the contribution of atomic gas.

%%%%%%%%%%%%%%%%%%%%%%%%%%%%%%%%%%%%%%%%%%%%%%%%%%%%%%%%%%%%%%
\begin{acknowledgements}
We thank the anonymous referee for the extremely constructive feedback. AC is grateful to Roberto Maiolino, as the idea for this work originated during her time in his group, and to Daniela Calzetti for valuable suggestions and stimulating discussions during her visit to INAF Arcetri Observatory. AC acknowledges support from the European Union under the Horizon Europe Marie Skłodowska-Curie Actions, Grant Agreement No. 101152973 (Panta Rhei). L.L. acknowledges support from the National Science and Technology Council of Taiwan under the grant NSTC 114-2112-M-001-041-MY3.HAP acknowledges support from the National Science and Technology Council of Taiwan under grant 113-2112-M-032-014-MY3. 
\end{acknowledgements}

%%%%%%%%%%%%%%%%%%%%%%%%%%%%%%%%%%%%%%%%%%%%%%%%%%%%%%%%%%%%%%
% WARNING
% Please note that we have included the references below in
% order to compile the document, but we ask you to:
%
% - use BibTeX with the regular commands:

\bibliographystyle{bibtex/aa} % style aa.bst
\bibliography{bibtex/myLib}% your references Yourfile.bib

@article{Bohlin1978,
  author = {Bohlin, R. C. and Savage, B. D. and Drake, J. F.},
  title = {A survey of interstellar H I from L-alpha absorption measurements. II},
  journal = {ApJ},
  year = {1978},
  volume = {224},
  pages = {132-142},
  doi = {10.1086/156357}
}

@article{Guver2009,
  author = {G{\"u}ver, T. and {\"O}zel, F.},
  title = {The relation between optical extinction and hydrogen column density in the Galaxy},
  journal = {MNRAS},
  year = {2009},
  volume = {400},
  pages = {2050-2053},
  doi = {10.1111/j.1365-2966.2009.15598.x}
}

@article{Brinchmann2013,
  author = {Brinchmann, J. and Charlot, S. and Bruzual, G.},
  title = {Gas and dust in star-forming galaxies},
  journal = {MNRAS},
  year = {2013},
  volume = {432},
  pages = {2112-2130},
  doi = {10.1093/mnras/stt571}
}

@article{ConcasPopesso2019,
  author = {Concas, A. and Popesso, P.},
  title = {The relation between gas and dust in local galaxies},
  journal = {MNRAS},
  year = {2019},
  volume = {486},
  pages = {L91-L95},
  doi = {10.1093/mnrasl/slz065}
}

@article{Boquien2013,
  author = {Boquien, M. and Boselli, A. and Buat, V. and others},
  title = {The relation between gas surface density and attenuation in galaxies},
  journal = {A\&A},
  year = {2013},
  volume = {554},
  pages = {A14},
  doi = {10.1051/0004-6361/201220768}
}

@article{BarreraBallesteros2021,
  author = {Barrera-Ballesteros, J. K. and Sánchez, S. F. and Barrera-Ballesteros, J. K. and others},
  title = {EDGE--CALIFA: molecular gas and dust attenuation relation},
  journal = {MNRAS},
  year = {2021},
  volume = {503},
  pages = {3643-3663},
  doi = {10.1093/mnras/stab705}
}

@article{Hunt2023,
  author  = {Hunt, L. K. and Belfiore, F. and Lelli, F. and Draine, B. T.
             and Marasco, A. and Garc{\'i}a-Burillo, S. and Venturi, G.
             and Combes, F. and Wei{\ss}, A. and Henkel, C. and Menten, K. M.
             and Annibali, F. and Casasola, V. and Cignoni, M. and McLeod, A.
             and Tosi, M. and Beltr{\'a}n, M. and Concas, A. and Cresci, G.
             and Ginolfi, M. and Kumari, N. and Mannucci, F.},
  title   = {Gas, dust, and the {CO}-to-molecular gas conversion factor in low-metallicity starbursts},
  journal = {A\&A},
  year    = {2023},
  volume  = {675},
  pages   = {A64},
  doi     = {10.1051/0004-6361/202245805}
}

@ARTICLE{Paspaliaris2025,
       author = {{Paspaliaris}, E.~D. and {Bianchi}, S. and {Corbelli}, E. and {Concas}, A.},
        title = "{Relating spatially resolved optical attenuation, dust, and gas in nearby galaxies}",
      journal = {\aap},
         year = 2025,
        month = oct,
       volume = {702},
          eid = {A264},
        pages = {A264},
          doi = {10.1051/0004-6361/202555133},
archivePrefix = {arXiv},
       eprint = {2509.01803},
 primaryClass = {astro-ph.GA},
       adsurl = {https://ui.adsabs.harvard.edu/abs/2025A&A...702A.264P}
}

@article{Saintonge2017,
  author = {Saintonge, Am{\'e}lie and Catinella, Barbara and Tacconi, Linda J. and others},
  title = {xCOLD GASS: the complete IRAM 30 m legacy survey of molecular gas for galaxy evolution studies},
  journal = {ApJS},
  year = {2017},
  volume = {233},
  pages = {22},
  doi = {10.3847/1538-4365/aa8264}
}

@article{York2000,
  author = {York, Donald G. and Adelman, J. and Anderson, John E. and others},
  title = {The Sloan Digital Sky Survey: Technical Summary},
  journal = {AJ},
  year = {2000},
  volume = {120},
  pages = {1579--1587},
  doi = {10.1086/301513}
}

@article{ScholteSaintonge2023,
  author = {Scholte, Dirk and Saintonge, Am{\'e}lie},
  title = {Cold gas mass measurements for the era of large optical spectroscopic surveys},
  journal = {MNRAS},
  year = {2023},
  volume = {518},
  number = {1},
  pages = {353--367},
  doi = {10.1093/mnras/stac3134}
}

@article{Salpeter1955,
  author = {Salpeter, Edwin E.},
  title = {The Luminosity Function and Stellar Evolution},
  journal = {ApJ},
  year = {1955},
  volume = {121},
  pages = {161},
  doi = {10.1086/145971}
}

@article{Lin2019,
  author = {Lin, Lihwai and Pan, Hsi-An and Ellison, Sara L. and others},
  title = {The ALMA-MaNGA QUEnching and STar formation (ALMaQUEST) survey. I. Molecular gas in MaNGA galaxies},
  journal = {ApJ},
  year = {2019},
  volume = {884},
  pages = {L33},
  doi = {10.3847/2041-8213/ab40ae}
}

@article{Casasola2022,
  author = {Casasola, V. and Bianchi, S. and Magrini, L. and et al.},
  title = {The dust-to-gas ratio and metallicity relation in nearby galaxies},
  journal = {A\&A},
  volume = {668},
  pages = {A130},
  year = {2022},
  doi = {10.1051/0004-6361/202244190}
}

@article{NattaPanagia1984,
  author = {Natta, A. and Panagia, N.},
  title = {Dust in H II regions: effects of geometry on observed extinction},
  journal = {ApJ},
  volume = {287},
  pages = {228--236},
  year = {1984},
  doi = {10.1086/162679}
}

@article{Disney1989,
  author = {Disney, M. J. and Davies, J. I. and Phillipps, S.},
  title = {Opacity and the distribution of light in spiral galaxies},
  journal = {MNRAS},
  volume = {239},
  pages = {939--970},
  year = {1989},
  doi = {10.1093/mnras/239.3.939}
}

@article{WittGordon1996,
  author = {Witt, A. N. and Gordon, K. D.},
  title = {Multiple scattering in clumpy media. I. Escape of stellar radiation from dusty galaxies},
  journal = {ApJ},
  volume = {463},
  pages = {681--693},
  year = {1996},
  doi = {10.1086/177282}
}

@article{WittGordon2000,
  author = {Witt, A. N. and Gordon, K. D.},
  title = {Multiple scattering in clumpy media. II. Galactic environments},
  journal = {ApJ},
  volume = {528},
  pages = {799--816},
  year = {2000},
  doi = {10.1086/308208}
}

@article{Galliano2018,
  author = {Galliano, F. and Galametz, M. and Jones, A. P.},
  title = {The interstellar dust properties of nearby galaxies},
  journal = {ARA\&A},
  volume = {56},
  pages = {673--713},
  year = {2018},
  doi = {10.1146/annurev-astro-081817-051900}
}

@article{Bundy2015,
  author = {Bundy, Kevin and Bershady, Matthew A. and Law, David R. and 
            Yan, Renbin and Drory, Niv and MacDonald, Nicholas and 
            Wake, David A. and Cherinka, Brian and Sánchez-Gallego, José R. and 
            et al.},
  title = {Overview of the SDSS-IV MaNGA Survey: Mapping Nearby Galaxies at Apache Point Observatory},
  journal = {ApJ},
  year = {2015},
  volume = {798},
  number = {1},
  pages = {7},
  doi = {10.1088/0004-637X/798/1/7}
}

@article{Lin2020,
  author = {Lin, Lin and Ellison, Sara L. and Pan, Hsi-An and 
            Sánchez, Sebastián F. and Bluck, Asa F. L. and 
            Thorp, Matthew D. and Moreno, Jorge and 
            Barrera-Ballesteros, Jorge and Sánchez-Menguiano, Laura and 
            Vogt, Frédéric P. A.},
  title = {ALMaQUEST. IV. The ALMA-MaNGA QUEnching and STar Formation (ALMaQUEST) Survey},
  journal = {ApJ},
  year = {2020},
  volume = {903},
  number = {2},
  pages = {145},
  doi = {10.3847/1538-4357/abba3a}
}

@article{Bolatto2013,
  author = {Bolatto, Alberto D. and Wolfire, Mark and Leroy, Adam K.},
  title = {The CO-to-H$_2$ Conversion Factor},
  journal = {ARA\&A},
  year = {2013},
  volume = {51},
  pages = {207-268},
  doi = {10.1146/annurev-astro-082812-140944}
}

@article{Sanchez2016a,
  author = {Sánchez, Sebastián F. and García-Benito, Rubén and Zibetti, Stefano and
            Sánchez-Blázquez, Patricia and Husemann, Bernd and Mendoza, M. A. and
            Galbany, Lluís and Falcón-Barroso, Jesús and Marino, R. A. and
            Mast, David and et al.},
  title = {Pipe3D, a pipeline to analyse integral field spectroscopy data: 
           I. New fitting philosophy of FIT3D},
  journal = {A\&A},
  year = {2016},
  volume = {594},
  pages = {A36},
  doi = {10.1051/0004-6361/201628661}
}

@article{Sanchez2016b,
  author = {Sánchez, Sebastián F. and Pérez, Enrique and Sánchez-Blázquez, Patricia and
            García-Benito, Rubén and Ibarra-Medel, H. and Marino, R. A. and
            Walcher, C. J. and Husemann, Bernd and Mast, David and
            Mendoza, M. A. and et al.},
  title = {Pipe3D, a pipeline to analyse integral field spectroscopy data:
           II. Analysis of the stellar population and emission lines},
  journal = {Rev. Mex. Astron. Astrofis.},
  year = {2016},
  volume = {52},
  pages = {171-220}
}

@article{Sanchez2022,
  author = {Sánchez, Sebastián F. and López-Cobá, Carlos and
            Quiroz, Felipe and et al.},
  title = {The SDSS-IV MaNGA Pipe3D Value-Added Catalog: 
           Public Release of Stellar Population and Emission-line Properties for 10,000+ Galaxies},
  journal = {ApJS},
  year = {2022},
  volume = {262},
  number = {2},
  pages = {36},
  doi = {10.3847/1538-4365/ac7b8f}
}

@article{Pettini2004,
  author = {Pettini, Max and Pagel, Beverly E. J.},
  title = {Oxygen and nitrogen abundances in extragalactic H II regions: implications for the origin and evolution of nitrogen},
  journal = {MNRAS},
  year = {2004},
  volume = {348},
  number = {L1},
  pages = {L59--L63},
  doi = {10.1111/j.1365-2966.2004.07591.x}
}

@article{Kauffmann2003,
  author = {Kauffmann, Guinevere and Heckman, Timothy M. and Tremonti, Christy and
            Brinchmann, Jarle and Charlot, Stéphane and White, Simon D. M. and
            Ridgway, Susan E. and Brinkmann, Jon and Fukugita, Masataka and
            Hall, Patrick B. and Ivezic, Željko and Richards, Gordon T. and Schneider, Donald P.},
  title = {The host galaxies of active galactic nuclei},
  journal = {MNRAS},
  year = {2003},
  volume = {346},
  number = {4},
  pages = {1055--1077},
  doi = {10.1046/j.1365-2966.2003.07154.x}
}

@article{Lang2014,
  author = {Lang, Peter and Wuyts, Stijn and Somerville, Rachel S. and
            van der Wel, Arjen and Rix, Hans-Walter and Newman, Andrew B. and
            Conselice, Christopher J. and Dickinson, Mark and 
            Faber, Sandra M. and Ferguson, Henry C. and et al.},
  title = {Bulge Growth and Quenching since z = 2.5 in CANDELS/3D-HST},
  journal = {ApJ},
  year = {2014},
  volume = {788},
  number = {1},
  pages = {11},
  doi = {10.1088/0004-637X/788/1/11}
}

@article{vanDerWel2014,
  author = {van der Wel, Arjen and Franx, Marijn and van Dokkum, Pieter G. and
            Skelton, Rosalind E. and Momcheva, Ivelina G. and Whitaker, Katherine E. and
            Brammer, Gabriel B. and Bell, Eric F. and Rix, Hans-Walter and
            Wuyts, Stijn and et al.},
  title = {3D-HST+CANDELS: The Evolution of the Galaxy Size–Mass Distribution since z = 3},
  journal = {ApJ},
  year = {2014},
  volume = {788},
  number = {1},
  pages = {28},
  doi = {10.1088/0004-637X/788/1/28}
}

@book{Osterbrock2006,
  author = {Osterbrock, Donald E. and Ferland, Gary J.},
  title = {Astrophysics of Gaseous Nebulae and Active Galactic Nuclei},
  edition = {2},
  year = {2006},
  publisher = {University Science Books},
  address = {Sausalito, CA}
}

@article{Cardelli1989,
  author = {Cardelli, Jason A. and Clayton, Geoffrey C. and Mathis, John S.},
  title = {The relationship between infrared, optical, and ultraviolet extinction},
  journal = {ApJ},
  year = {1989},
  volume = {345},
  pages = {245-256},
  doi = {10.1086/167900}
}

@article{Fitzpatrick1999,
  author = {Fitzpatrick, Edward L.},
  title = {Correcting for the Effects of Interstellar Extinction},
  journal = {PASP},
  year = {1999},
  volume = {111},
  number = {755},
  pages = {63--75},
  doi = {10.1086/316293}
}

@article{Draine2003,
  author = {Draine, B. T.},
  title = {Interstellar Dust Grains},
  journal = {ARA\&A},
  year = {2003},
  volume = {41},
  pages = {241--289},
  doi = {10.1146/annurev.astro.41.011802.094840}
}

@article{Kreckel2013,
  author = {Kreckel, Kathryn and Groves, Brent and Schinnerer, Eva and
            Johnson, Benjamin D. and Aniano, Guiliano and Croxall, Kevin and
            Calzetti, Daniela and Kennicutt, Robert C. and Schruba, Andreas and
            Leroy, Adam K.},
  title = {The Resolved Dust-to-gas Ratio and Attenuation in Nearby Galaxies},
  journal = {ApJ},
  year = {2013},
  volume = {771},
  number = {1},
  pages = {62},
  doi = {10.1088/0004-637X/771/1/62}
}

@article{Bigiel2008,
  author  = {Bigiel, F. and Leroy, A. and Walter, F. and Brinks, E. and de Blok, W. J. G. and Madore, B. and Thornley, M. D.},
  title   = {The Star Formation Law in Nearby Galaxies on Sub-Kpc Scales},
  journal = {AJ},
  volume  = {136},
  number  = {6},
  pages   = {2846--2871},
  year    = {2008},
  doi     = {10.1088/0004-6256/136/6/2846}
}

@article{Issa1990,
  author  = {Issa, M. R. and MacLaren, I. and Wolfendale, A. W.},
  title   = {The Ratio of Dust to Gas in Galaxies},
  journal = {A\&A},
  volume  = {236},
  pages   = {237--240},
  year    = {1990}
}

@article{Draine2007,
  author  = {Draine, B. T. and Li, A. and Dale, D. A. and others},
  title   = {Dust Masses, PAH Abundances, and Starlight Intensities in the SINGS Galaxy Sample},
  journal = {ApJ},
  volume  = {663},
  number  = {2},
  pages   = {866--894},
  year    = {2007},
  doi     = {10.1086/518306}
}

@article{Magdis2011,
  author  = {Magdis, G. E. and Daddi, E. and Elbaz, D. and others},
  title   = {The Evolving Interstellar Medium of Star-forming Galaxies Since z = 2 as Probed by Their Infrared Spectral Energy Distributions},
  journal = {ApJ},
  volume  = {740},
  number  = {1},
  pages   = {L15},
  year    = {2011},
  doi     = {10.1088/2041-8205/740/1/L15}
}

@article{Scoville2016,
  author  = {Scoville, N. and Sheth, K. and Aussel, H. and others},
  title   = {ISM Mass and the Star Formation Law at z = 1 to 6 from ALMA Continuum Observations},
  journal = {ApJ},
  volume  = {820},
  number  = {2},
  pages   = {83},
  year    = {2016},
  doi     = {10.3847/0004-637X/820/2/83}
}

@article{Sandstrom2013,
  author  = {Sandstrom, Karin M. and Leroy, Adam K. and Walter, Fabian and others},
  title   = {The CO-to-H$_2$ Conversion Factor and Dust-to-Gas Ratio on Kiloparsec Scales in Nearby Galaxies},
  journal = {ApJ},
  volume  = {777},
  number  = {1},
  pages   = {5},
  year    = {2013},
  doi     = {10.1088/0004-637X/777/1/5}
}

@article{ChiangSandstrom2023,
  author  = {Chiang, I-Da and Sandstrom, Karin M. and Chastenet, J. and others},
  title   = {Resolved Variations in the CO-to-H$_2$ Conversion Factor Across Nearby Galaxies},
  journal = {ApJ},
  volume  = {958},
  number  = {2},
  pages   = {118},
  year    = {2023},
  doi     = {10.3847/1538-4357/ad0030}
}

@article{Grootes2013,
  author = {Grootes, M. W. and Tuffs, R. J. and Popescu, C. C. and Robotham, A. S. G. and Kelvin, L. S. and Driver, S. P. and Baldry, I. K. and Bamford, S. P. and Hopkins, A. M. and Liske, J. and others},
  title = {Galaxy And Mass Assembly (GAMA): Dust attenuation in spiral galaxies from 1000{\AA} to 2.1\,$\mu$m},
  journal = {ApJ},
  volume = {766},
  number = {1},
  pages = {59},
  year = {2013},
  doi = {10.1088/0004-637X/766/1/59}
}

@article{Downes1998,
  author = {Downes, D. and Solomon, P. M.},
  title = {Rotating Nuclear Rings and Extreme Starbursts in Ultraluminous Galaxies},
  journal = {ApJ},
  volume = {507},
  number = {2},
  pages = {615--654},
  year = {1998},
  doi = {10.1086/306339}
}

@article{Leroy2011,
  author = {Leroy, A. K. and Bolatto, A. and Gordon, K. and Sandstrom, K. and Gratier, P. and Rosolowsky, E. and Engelbracht, C. W. and Mizuno, N. and Roman-Duval, J. and Bot, C. and others},
  title = {Heracles: The H$_2$-to-CO Conversion Factor from Dust Emission across the Local Group},
  journal = {ApJ},
  volume = {737},
  number = {1},
  pages = {12},
  year = {2011},
  doi = {10.1088/0004-637X/737/1/12}
}

@article{Bolatto2017,
  author = {Bolatto, A. D. and Wong, T. and Utomo, D. and Blitz, L. and Colombo, D. and Leroy, A. K. and Rosolowsky, E. and Sandstrom, K. and Vogel, S. and others},
  title = {The EDGE-CALIFA Survey: Interferometric Observations of 126 Galaxies with CARMA},
  journal = {ApJ},
  volume = {846},
  number = {2},
  pages = {159},
  year = {2017},
  doi = {10.3847/1538-4357/aa861d}
}

@article{Wong2024,
  author = {Wong, T. and Bolatto, A. D. and Utomo, D. and Leroy, A. K. and Rosolowsky, E. and Colombo, D. and Sandstrom, K. and Blitz, L. and Vogel, S. and others},
  title = {The EDGE-CALIFA Survey: Final Data Release and Legacy Products},
  journal = {ApJS},
  volume = {270},
  number = {2},
  pages = {32},
  year = {2024},
  doi = {10.3847/1538-4365/ad1b4d}
}

@article{Leroy2008,
  author = {Leroy, A. K. and Walter, F. and Brinks, E. and Bigiel, F. and de Blok, W. J. G. and Madore, B. and Thornley, M. D.},
  title = {The Star Formation Efficiency in Nearby Galaxies: Measuring Where Gas Forms Stars Effectively},
  journal = {AJ},
  volume = {136},
  number = {6},
  pages = {2782--2845},
  year = {2008},
  doi = {10.1088/0004-6256/136/6/2782}
}

@article{Piotrowska2020,
  author = {Piotrowska, Joanna M. and Bluck, Asa F. L. and Maiolino, Roberto and Concas, Alice and Peng, Yingjie},
  title = {Towards a deeper understanding of the physics driving galaxy quenching -- inferring trends in the gas content via extinction},
  journal = {MNRAS: Letters},
  volume = {492},
  number = {1},
  pages = {L6--L10},
  year = {2020},
  doi = {10.1093/mnrasl/slz177}
}

@article{PopessoConcas2020,
  author = {Popesso, P. and Concas, A. and Morselli, L. and Rodighiero, G. and Enia, A. and Quai, S.},
  title = {The dust and cold gas content of local star-forming galaxies},
  journal = {MNRAS},
  volume = {496},
  number = {3},
  pages = {2531--2541},
  year = {2020},
  doi = {10.1093/mnras/staa1651}
}

@article{SaintongeCatinella2022,
  author = {Saintonge, Am\'elie and Catinella, Barbara},
  title = {The Cold Gas Content of Galaxies},
  journal = {ARA\&A},
  year = {2022},
  volume = {60},
  pages = {319--361},
  doi = {10.1146/annurev-astro-021022-043545}
}

@article{Tacconi2020,
  author = {Tacconi, Linda J. and Genzel, Reinhard and Sternberg, Amiel},
  title = {The Evolution of the Star-Forming Interstellar Medium Across Cosmic Time},
  journal = {ARA\&A},
  year = {2020},
  volume = {58},
  pages = {157--203},
  doi = {10.1146/annurev-astro-082812-141034}
}

@article{Ellison2024,
  author = {Ellison, Sara L. and Pan, Hsi-An and Bluck, Asa F. L. and Krumholz, Mark R. and Lin, Lihwai and Hunt, Leslie and Corbelli, Edvige and Thorp, Mallory D. and Barrera-Ballesteros, Jorge and Sanchez, Sebastian F. and Scudder, Jillian M. and Quai, Salvatore},
  title = {The ALMaQUEST Survey XI: A strong but non-linear relationship between star formation and dynamical equilibrium pressure},
  journal = {MNRAS},
  year = {2024},
  volume = {527},
  number = {4},
  pages = {10201--10219},
  doi = {10.1093/mnras/stad3778}
}

@article{CharlotFall2000,
  author = {Charlot, S. and Fall, S. M.},
  title = {A Simple Model for the Absorption of Starlight by Dust in Galaxies},
  journal = {ApJ},
  year = {2000},
  volume = {539},
  number = {2},
  pages = {718--731},
  doi = {10.1086/309250}
}

@article{VazquezMata2025,
  author       = {V{\'a}zquez-Mata, J. A. and Hern{\'a}ndez-Toledo, H. M. and Avila-Reese, V. and Rodr{\'i}guez-Puebla, A. and Mart{\'i}nez-V{\'a}zquez, L. A. and Herrera-Endoqui, M. and Lacerna, I. and Mascherpa, L. C. and Morell, D. F.},
  title        = {Visual morphological classification of the full MaNGA DR17 sample: a general characterization},
  journal      = {MNRAS},
  year         = {2025},
  volume       = {544},
  number       = {1},
  pages        = {1056--1084},
  doi          = {10.1093/mnras/staf1784},
}

@article{Kewley2001,
  author = {Kewley, Lisa J. and Dopita, Michael A. and Sutherland, Ralph S. and Heisler, C. A. and Trevena, John},
  title = {Theoretical Modeling of Starburst Galaxies},
  journal = {ApJ},
  volume = {556},
  number = {1},
  pages = {121--140},
  year = {2001},
  doi = {10.1086/321545}
}

@ARTICLE{Calzetti1994,
  author  = {{Calzetti}, D. and {Kinney}, A.~L. and {Storchi-Bergmann}, T.},
  title   = "{Dust Extinction of the Stellar Continua in Starburst Galaxies: The Ultraviolet and Optical Extinction Law}",
  journal = {\apj},
  year    = 1994,
  month   = jul,
  volume  = {429},
  pages   = {582--601},
  doi     = {10.1086/174346},
  adsurl  = {https://ui.adsabs.harvard.edu/abs/1994ApJ...429..582C}
}

@article{Calzetti2001,
  author  = {Calzetti, Daniela},
  title   = {The Dust Opacity of Star-forming Galaxies},
  journal = {PASP},
  year    = {2001},
  volume  = {113},
  number  = {790},
  pages   = {1449--1485},
  doi     = {10.1086/324269}
}

@ARTICLE{Schlegel1998,
       author = {{Schlegel}, David J. and {Finkbeiner}, Douglas P. and {Davis}, Marc},
        title = "{Maps of Dust Infrared Emission for Use in Estimation of Reddening and Cosmic Microwave Background Radiation Foregrounds}",
      journal = {\apj},
         year = 1998,
        month = jun,
       volume = {500},
       number = {2},
        pages = {525-553},
          doi = {10.1086/305772},
       eprint = {astro-ph/9710327},
 archivePrefix = {arXiv}
}

@ARTICLE{CidFernandes2011,
       author = {{Cid Fernandes}, R. and {Stasi{\'n}ska}, G. and
                 {Mateus}, A. and {Vale Asari}, N.},
        title = "{A comprehensive classification of galaxies in the Sloan Digital Sky Survey: how to tell true from fake AGN?}",
      journal = {\mnras},
         year = 2011,
        month = may,
       volume = {413},
       number = {3},
        pages = {1687-1699},
          doi = {10.1111/j.1365-2966.2011.18244.x}
}

@ARTICLE{Kewley2006,
       author = {{Kewley}, Lisa J. and {Groves}, Brent and {Kauffmann}, Guinevere and {Heckman}, Tim},
        title = "{The host galaxies and classification of active galactic nuclei}",
      journal = {\mnras},
         year = 2006,
        month = nov,
       volume = {372},
       number = {3},
        pages = {961--976},
          doi = {10.1111/j.1365-2966.2006.10859.x},
       adsurl = {https://ui.adsabs.harvard.edu/abs/2006MNRAS.372..961K}
}

@article{Baldwin1981,
  author  = {{Baldwin}, J. A. and {Phillips}, M. M. and {Terlevich}, R.},
  title   = {Classification parameters for the emission-line spectra of extragalactic objects},
  journal = {PASP},
  year    = {1981},
  volume  = {93},
  pages   = {5--19},
  doi     = {10.1086/130766}
}
% - join the .bib files when you upload your source files

%%%%%%%%%%%%%%%%%%%%%%%%%%%%%%%%%%%%%%%%%%%%%%%%%%%%%%%%%%%%%%%
% Appendices must be placed after   \end{thebibliography}
% They will be placed automatically on a new page.
%%%%%%%%%%%%%%%%%%%%%%%%%%%%%%%%%%%%%%%%%%%%%%%%%%%%%%%%%%%%%%%
\begin{appendix}
%%%%%%%%%%%%%%%%%%%%%%%%%%%%%%%%%%%%%%%%%%%%%%%%%%%%%%%%%%%%%%%
% In the PDF output, floats should be placed
% under their own appendix, not before the title, nor after the
% title of the next appendix.

% In short appendices, onecolumn floats (\figure*
% or \table*) will generate a blank page.
% To prevent this behaviour, a few examples are provided here. 

% In case you have a lot of floating objects for little text and the 
% LaTeX engine moves the floats away from their context, the command
% \FloatBarrier of the “placeins” package will empty the
% float buffer and place all stored floats in the continuity.

% If you still encounter problems with wide floats placement,
% just use the onecolumn environment throughout the appendices.
%%%%%%%%%%%%%%%%%%%%%%%%%%%%%%%%%%%%%%%%%%%%%%%%%%%%%%%%%%%%%%%

%____________________________________________________________
%       Wide floats at the start of an appendix: first method
%-------------------------------------------------------------
% To prevent a blank page after the start of an appendix:
% - Switch to one \onecolumn first
% - Declare the section title
% - Declare the onecolumn float with the parameter [ht!]
% - Revert to \twocolumn at the end of the section

\onecolumn
\section{Properties of the ALMaQUEST galaxy sample}
\label{app_table}

{Table~\ref{tab:sample} summarises the main global properties of the 51 ALMaQUEST galaxies included in the final sample analysed in this work.}

% table made with table_ALMaQUEST_sample.py
%\input{table_ALMaQUEST_sample}
\begin{table*}[ht!]
\centering
\caption{{Global properties of the 51 ALMaQUEST galaxies included in the final sample.}}
\label{tab:sample}
\begin{tabular}{lccccc}
\hline
\hline
MaNGA Plate-IFU & $z$ & $\log(M_\star/M_\odot)$ & $\log({\rm SFR}/[M_\odot\,{\rm yr}^{-1}])$ & $b/a$ & Hubble type \\
\hline
7815-12705 & 0.0296 & 10.83 & 0.42 & 0.34 & Sc \\
7975-6104 & 0.0792 & 11.01 & 0.61 & 0.88 & E/S0 \\
7977-12705 & 0.0272 & 10.85 & 0.47 & 0.67 & Sbc \\
7977-3703 & 0.0278 & 10.35 & 0.40 & 0.80 & Sa \\
7977-3704 & 0.0272 & 10.36 & -0.39 & 0.66 & Sab \\
7977-9101 & 0.0266 & 11.23 & 0.14 & 0.54 & Sa \\
7977-9102 & 0.0633 & 10.93 & 0.83 & 0.63 & Sbc \\
8077-6104 & 0.0460 & 10.73 & 0.65 & 0.93 & Sc \\
8077-9101 & 0.0432 & 10.41 & -0.09 & 0.18 & Sb \\
8078-12701 & 0.0270 & 10.95 & 0.40 & 0.38 & Sbc \\
8078-12703 & 0.0283 & 10.81 & 0.14 & 0.77 & Sbc \\
8078-6103 & 0.0286 & 10.75 & 0.61 & 0.59 & Sbc \\
8078-6104 & 0.0445 & 10.41 & 0.23 & 0.44 & Sb \\
8081-3704 & 0.0540 & 10.56 & 0.96 & 0.96 & Sc \\
8081-9101 & 0.0285 & 10.60 & 0.32 & 0.55 & Sa \\
8081-9102 & 0.0341 & 10.66 & 0.24 & 0.17 & Sbc \\
8082-12701 & 0.0270 & 10.48 & 0.12 & 0.62 & Sbc \\
8082-6103 & 0.0242 & 10.31 & 0.39 & 0.74 & Sbc \\
8082-9102 & 0.0365 & 10.74 & 0.73 & 0.31 & Sb \\
8083-12702 & 0.0210 & 11.22 & 0.67 & 0.74 & Sc \\
8083-12703 & 0.0247 & 10.46 & 0.32 & 0.30 & Sb \\
8083-6101 & 0.0268 & 10.30 & -0.88 & 0.23 & Sbc \\
8083-9101 & 0.0385 & 11.14 & 0.59 & 0.33 & Sbc \\
8084-12705 & 0.0254 & 10.45 & -0.02 & 0.22 & Sc \\
8084-3702 & 0.0221 & 10.23 & 0.43 & 0.66 & Sb \\
8085-12701 & 0.0298 & 10.43 & 0.59 & 0.52 & Scd \\
8085-3704 & 0.0371 & 10.72 & 0.66 & 0.52 & Sb \\
8086-9101 & 0.0400 & 10.94 & 0.12 & 0.50 & Sab \\
8155-6102 & 0.0308 & 10.36 & 0.35 & 0.89 & Sc \\
8156-3701 & 0.0527 & 10.52 & 0.87 & 0.73 & Scd \\
8241-12705 & 0.0272 & 10.40 & 0.00 & 0.49 & Sc \\
8241-3703 & 0.0291 & 10.11 & 0.25 & 0.94 & Sbc \\
8241-3704 & 0.0662 & 11.00 & 1.21 & 0.95 & Sbc \\
8450-6102 & 0.0420 & 10.43 & 0.64 & 0.76 & Sc \\
8615-12702 & 0.0209 & 10.20 & 0.02 & 0.27 & Scd \\
8615-3703 & 0.0185 & 10.19 & 0.40 & 0.55 & Sa \\
8615-9101 & 0.0335 & 10.58 & 0.03 & 0.26 & Sab \\
8616-12702 & 0.0308 & 10.76 & -0.24 & 0.78 & Sab \\
8616-6104 & 0.0543 & 10.77 & 0.26 & 0.45 & Sb \\
8616-9101 & 0.0920 & 11.10 & 0.75 & 0.50 & Sb \\
8616-9102 & 0.0304 & 10.44 & 0.65 & 0.82 & Scd \\
8618-9102 & 0.0433 & 10.45 & 0.42 & 0.33 & Sb \\
8623-12702 & 0.0269 & 10.71 & -0.35 & 0.17 & Sc \\
8623-6104 & 0.0970 & 11.28 & 1.18 & 0.47 & Sab \\
8655-3701 & 0.0715 & 11.16 & 1.12 & 0.55 & Sb \\
8655-9102 & 0.0451 & 10.42 & 0.28 & 0.71 & Sbc \\
8950-12705 & 0.0253 & 10.53 & -0.41 & 0.15 & Sc \\
8952-6104 & 0.0284 & 10.33 & 0.46 & 0.93 & Sc \\
9195-3703 & 0.0272 & 10.39 & 0.47 & 0.56 & Sa \\
9195-9101 & 0.0569 & 10.74 & 0.39 & 0.81 & Sb \\
9512-3704 & 0.0546 & 10.70 & 0.14 & 0.68 & Sa \\
\hline
\end{tabular}

\tablefoot{Values are taken from the PIPE3D Value-Added Catalogue, the NASA-Sloan Atlas (NSA), and the MaNGA Visual Morphology Value-Added Catalogue.}
\end{table*}

\twocolumn

\section{The Effect of dust geometry on the $\Sigma_{\rm dust}$--$\tau_V^{\rm eff}$ relation}
\label{app1}

\begin{figure*}%[!t]   ;appendixA.py 
   \centering
   \includegraphics[angle=0,width=\hsize]
   {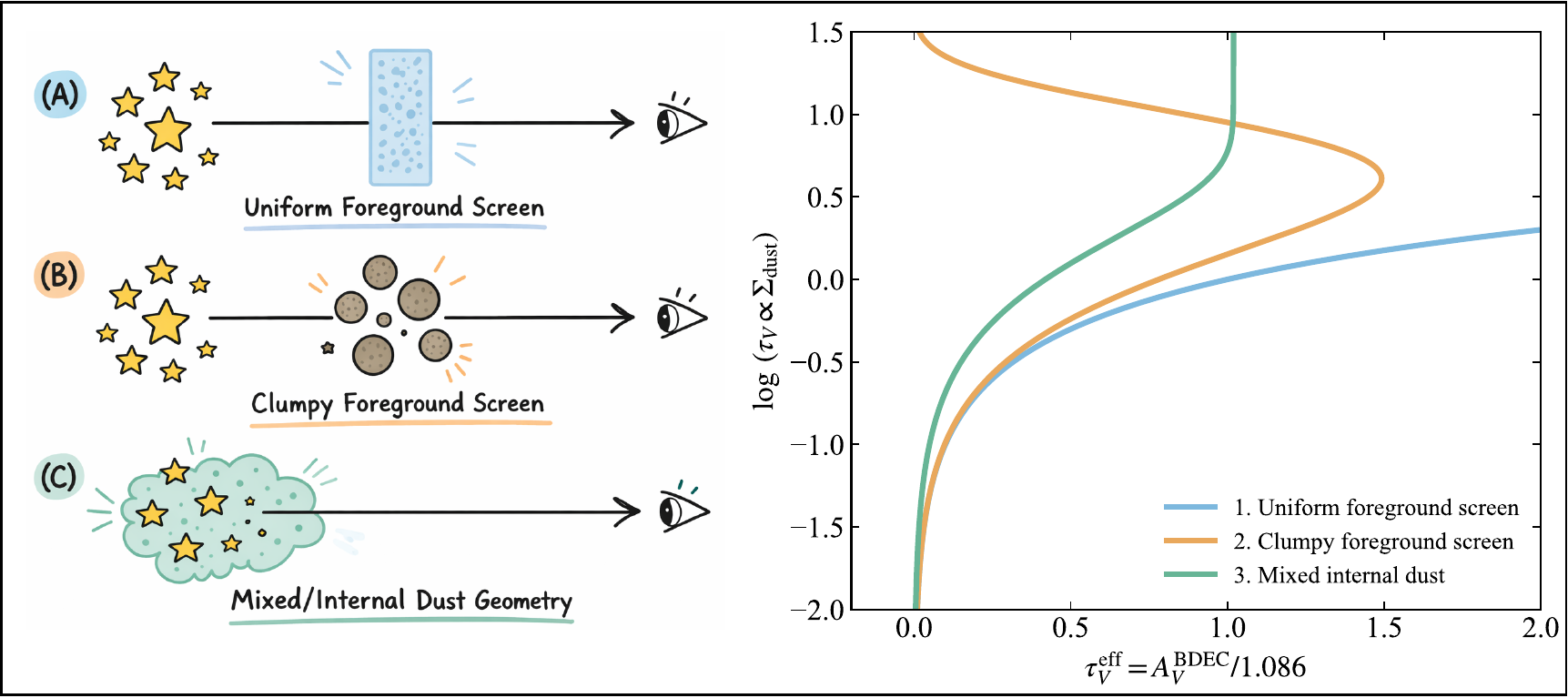}%{appendix_fig1_geometries_balmer_only.pdf}
   \caption[caption.]
{Relation between the effective optical depth, $\tau_V^{\rm eff}$, inferred from the Balmer decrement, and the true V-band optical depth, $\tau_V$ (proportional to the dust surface density $\Sigma_{\rm dust}$), for the three dust geometries illustrated in the left panel and discussed in Appendix~\ref{app1}: (A) uniform foreground screen (blue), (B) clumpy foreground screen (orange), and (C) mixed/internal dust geometry (green). The left panel shows schematic representations of the relative distribution of dust and emitting sources in each case, while the right panel shows the corresponding $\tau_V^{\rm eff}$–$\tau_V$ relations; the same colour coding is used in both panels. The uniform foreground screen yields a one-to-one relation by construction, whereas clumpy and mixed geometries produce increasingly non-linear mappings, reducing the sensitivity of $\tau_V^{\rm eff}$ to $\tau_V$ at large optical depth.}
              \label{FigAPP}%
   \end{figure*}

The dust surface density, $\Sigma_{\rm dust}$, is directly proportional to the true V-band optical depth, $\tau_V$. However, the effective optical depth inferred from the Balmer decrement, $\tau_V^{\rm eff}$, may differ from $\tau_V$ depending on the relative distribution of dust and emitting regions \citep[e.g.][]{NattaPanagia1984, Calzetti1994, Calzetti2001}. Here, we explore how different dust--emitter geometries affect the observed $\Sigma_{\rm mol}$--$\tau_V^{\rm eff}$ relation. To illustrate this effect, we consider the dust geometries discussed by \citet{Calzetti1994}. In the no-scattering limit adopted here, these reduce to three independent cases, shown schematically in the left-hand panel of Fig.~\ref{FigAPP}: (A) a uniform foreground screen, (B) a clumpy foreground screen, and (C) a mixed/internal dust geometry. Following the nomenclature of \citet[Appendix A]{Calzetti2001}, we distinguish between the true optical depth, $\tau_V$, associated with the dust column, and the effective extinction inferred from the observed emission. We denote the extinction derived from the Balmer decrement, following Equations~2 and 3 of the main text, as $A_V$ and define the corresponding effective optical depth as
\begin{equation}
\tau_V^{\rm eff} \equiv \frac{\ln 10}{2.5} A_V
\label{eq:tauveff_def}
\end{equation}
where we have used the exact relation $A_V=(2.5/\ln 10),\tau_V$ for a foreground screen.  
For simplicity, we omit inclination corrections throughout this Appendix. Using $A_V=R_V E(B-V)$ and the definition of the Balmer decrement adopted in the main text, the effective optical depth can be written as
\begin{equation}
\tau_V^{\rm eff}=
\eta_V
\log
\left(
\frac{T_{{\rm H}\alpha}}
{T_{{\rm H}\beta}}
\right),
\label{eq:tauveff_general}
\end{equation}
where $T_\lambda$ is the transmission at wavelength $\lambda$, and
\begin{equation}
\eta_V \equiv
\frac{R_V\ln 10}
{k({\rm H}\beta)-k({\rm H}\alpha)}.
\label{eq:etaV_def}
\end{equation}
For the CCM89 extinction curve adopted here, with
$R_V = 3.1$, $k(\mathrm{H}\alpha) = 2.53$, and
$k(\mathrm{H}\beta) = 3.61$, we obtain
$\eta_V \simeq 6.6084$.
The optical depths at the Balmer wavelengths are related to the true
$V$-band optical depth by
\begin{align}
\tau_{\mathrm{H}\alpha}
&=
\frac{k(\mathrm{H}\alpha)}{R_V}\,\tau_V
=
0.81613\,\tau_V,
\\
\tau_{\mathrm{H}\beta}
&=
\frac{k(\mathrm{H}\beta)}{R_V}\,\tau_V
=
1.16452\,\tau_V.
\end{align}
The corresponding $\tau_V^{\mathrm{eff}}$--$\tau_V$ relations for the three geometries are given below and shown in  Fig.~\ref{FigAPP}.
\\

\subsection*{A) Uniform Foreground Screen}

We adopt the uniform foreground-screen geometry as our reference model. In this case, $T_\lambda=e^{-\tau_\lambda}$, and therefore
\begin{equation}
\begin{split}
\tau_V^{\rm eff}
&=
\eta_V
\log
\left(
\frac{e^{-\tau_{{\rm H}\alpha}}}
{e^{-\tau_{{\rm H}\beta}}}
\right)\
&=
\eta_V
\frac{\tau_{{\rm H}\beta}-\tau_{{\rm H}\alpha}}
{\ln 10}\
&=
\tau_V.
\end{split}
\label{eq:screen_tauveff}
\end{equation}
Thus, for a uniform foreground screen, the optical depth inferred from the Balmer decrement exactly traces the true dust optical depth.

\subsection*{B) Clumpy Foreground Screen}

We model the clumpy foreground screen as a distribution of identical clumps 
following Poisson statistics, with a mean number $N_c$ of clumps along the 
line of sight \citep{NattaPanagia1984}. For such a geometry, the mean 
transmission at wavelength $\lambda$ is
$
T_\lambda
=
\exp\left[
-N_c\left(1-e^{-\tau_\lambda/N_c}\right)
\right],
$ where $\tau_\lambda/N_c$ is the optical depth of an individual clump. The 
corresponding effective optical depth inferred from the Balmer decrement is

\begin{equation}
\tau_V^{\mathrm{eff}}
=
\frac{\eta_V}{\ln 10} N_c
\left[
e^{-\tau_{\mathrm{H}\alpha}/N_c}
-
e^{-\tau_{\mathrm{H}\beta}/N_c}
\right].
\end{equation}
Or in terms of $\tau_V$:
\begin{equation}
\tau_V^{\mathrm{eff}}
=
\frac{\eta_V}{\ln 10} N_c
\left[
e^{-0.81613\,\tau_V/N_c}
-
e^{-1.16452\,\tau_V/N_c}
\right].
\end{equation}
We adopt $N_c = 4$ for the example shown in Fig.~A1. As individual clumps 
become optically thick, the extinction becomes increasingly grey and the 
Balmer decrement progressively loses sensitivity to the true optical depth, 
causing $\tau_V^{\mathrm{eff}}$ to depart from $\tau_V$.

\subsection*{C) Mixed/Internal Dust Geometry}

For a uniform mixture of emitters and absorbers, the transmission is
$
T_\lambda=\frac{1 - e^{-\tau_\lambda}}{\tau_\lambda}.
$ The corresponding effective optical depth inferred from the Balmer decrement is
\begin{equation}
\tau_V^{\mathrm{eff}}
=
\eta_V
\log
\left[
\frac{
(1-e^{-\tau_{\mathrm{H}\beta}})/\tau_{\mathrm{H}\beta}
}{
(1-e^{-\tau_{\mathrm{H}\alpha}})/\tau_{\mathrm{H}\alpha}
}
\right].
\end{equation}
In terms of $\tau_V$, this becomes:
\begin{equation}
\tau_V^{\mathrm{eff}}
=
\eta_V
\log
\left[
\frac{
(1-e^{-1.16452\,\tau_V})/(1.16452\,\tau_V)
}{
(1-e^{-0.81613\,\tau_V})/(0.81613\,\tau_V)
}
\right].
\end{equation}
In this geometry, $\tau_V^{\mathrm{eff}}$ becomes progressively less sensitive 
to the true optical depth as $\tau_V$ increases and approaches a finite 
asymptotic value at large $\tau_V$.

The resulting mappings between $\tau_V^{\mathrm{eff}}$ and $\tau_V$ for the three cases are shown 
in the right-hand panel of Fig.~A1, alongside schematic representations of 
the corresponding geometries in the left-hand panel. The uniform foreground 
screen follows the one-to-one relation, while departures from this relation 
in the clumpy and mixed geometries illustrate how the optical depth inferred 
from the Balmer decrement can differ from the true optical depth associated 
with the dust column.

%______________________________________________
%______________________________________________ 

\clearpage

\end{appendix}
\end{document}